\documentclass[reprint,amsmath,amssymb,aps,floatfix,superscriptaddress]{revtex4-2}

\usepackage{graphicx}
\usepackage{dcolumn}
\usepackage{bm}
\usepackage{physics}
\usepackage{mathtools}
\usepackage{relsize}
\usepackage{bigints}
\usepackage{helvet}
\usepackage{amsmath}
\usepackage{amsbsy}
\usepackage{color}
\usepackage{mdframed}
\usepackage{tikz,xcolor}
\usepackage{placeins}
\usepackage[
    caption=false,
    font=normalsize,
    labelfont=bf
]{subfig}
\usepackage{array} % For advanced column formatting
\usepackage{booktabs} % For better horizontal rules
\usepackage{adjustbox} % For adjusting table width
\usepackage{float}
\usepackage{enumitem}
\usepackage[colorlinks=true, allcolors=blue]{hyperref}

\usepackage{nameref}

\usepackage{cleveref}

\usepackage{academicons}
\usepackage{blindtext}
\usepackage{lipsum}

\def\orcid#1{\kern .08em\href{https://orcid.org/#1}{\includegraphics[keepaspectratio,width=1em]{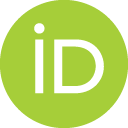}}} 

\begin{document}

\preprint{APS/123-QED}

\title{Finite-time thermodynamics of an autonomous Maxwell refrigerator with sequential thermal contacts}
\author{Kiran Vijayakumar \orcid{0000-0003-3960-2589}}
\email{kiran.vktm@gmail.com, kiran.v@apctp.org}
\affiliation{Asia Pacific Center for Theoretical Physics, Pohang, Gyeongbuk 37673, Republic of Korea}
\author{Toby Joseph \orcid{0000-0001-6682-9223}}
\email{toby@goa.bits-pilani.ac.in}
\affiliation{Department of Physics, BITS Pilani K K Birla Goa Campus, 
Zuarinagar 403726, Goa, India}
\author{Jong-Min Park \orcid{0000-0002-5315-5976}}
\email{jongmin.park@apctp.org}
\affiliation{Asia Pacific Center for Theoretical Physics, Pohang, Gyeongbuk 37673, Republic of Korea}
\affiliation{Department of Physics, Pohang University of Science and Technology, Pohang 37673, Republic of Korea}

\date{\today}

\begin{abstract}

\noindent We investigate a finite-time autonomous Maxwell
refrigerator in which a two-state demon interacts
sequentially with hot and cold thermal reservoirs
at temperatures $T_h$ and $T_c$, respectively,
while processing a stream of bits.
We examine the finite-time performance of the
device in both its refrigerator mode, where
information is consumed to transfer heat from
the cold to the hot reservoir, and its erasure
mode, where heat flow generates a low-entropy
information resource.
For equal thermal relaxation times, we derive
exact expressions for the optimal allocation
of the cycle time between the two thermal contacts
and the corresponding mean heat transfer per cycle
between the reservoirs, for arbitrary cycle durations.
At fixed incoming-bit bias and cycle duration, the
optimal allocation is independent of the hot-reservoir
temperature.
In the refrigerator regime, the cooling power,
single-bit Shannon entropy increase, and
coefficient of performance (COP) attain their maxima
at the same allocation for fixed bias and cycle duration.
In contrast, under the maximum cooling-per-cycle
condition, varying the total cycle duration at
optimal allocation reveals a trade-off between
cooling power and COP.
The cooling power decreases monotonically with the
cycle duration at any fixed allocation and bias in the
refrigerator regime. The maximum cooling power approaches
a finite upper bound in the short-cycle-time limit,
while the corresponding COP vanishes.
In the erasure regime, we define and optimize the corresponding erasure power.
As in the refrigerator regime, we establish
analytically that the maximum erasure power
approaches a finite value as the cycle duration
tends to zero.
Furthermore, we show analytically that the efficiency
at maximum erasure power approaches
$\eta_C/(2-\eta_C)$ in the high-temperature limit
at fixed reservoir-temperature ratio, independently
of the cycle duration, where $\eta_C=1-T_c/T_h$
is the Carnot efficiency.
This limiting value coincides with the upper
efficiency-at-maximum-power bound of
low-dissipation heat engines.
Our results provide analytical insights into
the finite-time optimization of autonomous
information engines and show how characteristic
features of finite-time thermodynamics emerge
when information acts as a thermodynamic resource.

%\begin{description}
%use the optional argument of the \verb+\item+ command to give the category of each %item. 
%\end{description}
\end{abstract}

\maketitle

\section{Introduction}

The recognition that information possesses thermodynamic value has profoundly reshaped our understanding of the second law of thermodynamics. Maxwell's celebrated thought experiment, in which a hypothetical demon appears to violate the second law by using information about molecular motion to transfer heat against a temperature gradient, initiated more than a century of investigation into the relationship between information and thermodynamics \cite{ClerkMaxwell:1871:TH}. Modern developments have established that there is no contradiction with the second law once the thermodynamic cost of information processing is properly taken into account \cite{Smoluchowski1912,Szilard1929,Feynman:1963:FLP,brillouin1951maxwell,OPenrose1979,Maruyama2009,Maroney:2009,brillouin1951maxwell,gabor1961iv,rothstein1951information,Bennett1982,Bennett1985}. As a result, information is now understood to be a thermodynamic resource, laying the foundations of modern information thermodynamics \cite{sagawa2010generalized,sagawa2009minimal,Parrondo2015,sagawa2012,ashida2014general}. These developments also stimulated extensive studies of systems that exploit information to perform thermodynamic tasks, giving rise to what are now collectively known as information engines. Such ideas have since been explored experimentally in a variety of classical \cite{toyabe2010experimental,Berut2012,saha2021maximizing,paneru2018lossless,paneru2018optimal} and quantum systems \cite{koski2014experimental, PhysRevResearch.2.032025,averin2011maxwell, camati2016experimental,
naghiloo2018information,chida2017power}. More recently, information thermodynamics has provided new insights into the operation of molecular-scale machines, where information flow and energy transduction can become deeply intertwined \cite{annurev_2025_molecu,sivak23,Amano2022,n121-br2w}.

Information engines may be broadly classified into nonautonomous and autonomous devices. In nonautonomous information engines, measurements are performed explicitly, and the measurement outcomes are used to modify an externally controlled parameter or protocol of the system \cite{toyabe2010experimental,saha2021maximizing,PhysRevE.93.032146}. Autonomous information engines, by contrast, operate without externally imposed measurement-feedback cycles; information acquisition, storage, and utilization emerge naturally from the dynamics of the system itself \cite{Mandal2012}.
Such autonomous architectures are particularly interesting because they provide minimal models for microscopic machines in which information and thermodynamic resources are continuously exchanged \cite{Horowitz2014}.

Among the many autonomous information engines proposed in the literature, one of the most influential is the Maxwell refrigerator (MR) introduced by Mandal, Quan, and Jarzynski \cite{Mandal2013a}. In this model, a two-state demon interacts with a stream of bits (information reservoir) while the demon--bit system remains simultaneously coupled to a hot and cold thermal reservoirs. Depending on the statistics of the incoming bits, the device can function either as a refrigerator or as an information eraser. In the refrigerator regime, the device transfers heat from the cold reservoir to the hot reservoir  by rectifying thermal fluctuations at the expense of increased entropy of the stream of bits. In the erasure regime, the device reduces the entropy of the outgoing stream of bits by 
extracting heat from the hot reservoir. The model provided one of the first exactly solvable demonstrations that information can be consumed as a thermodynamic resource to drive heat against a temperature gradient.

Subsequently, a modified version employing sequential rather than simultaneous thermal contacts was investigated under the assumption that each contact is sufficiently long for equilibration to occur \cite{PhysRevE.103.022131}. In this equilibrium MR model, the demon first relaxes in contact with the hot reservoir and then interacts jointly with the current bit while coupled to the cold reservoir. 
This formulation allowed an analytical study of the
refrigerator and erasure modes of operation, including
their reversible limits and the behavior of the
efficiency and coefficient of performance (COP)
under optimal operating conditions.

However, the assumption of complete equilibration
implies an effectively infinite cycle duration.
Consequently, the model could characterize heat
transfer and information processing only on a
per-cycle basis, while rate-based quantities such
as cooling power and erasure power necessarily
vanished. It therefore left open the question of how the performance of the device is modified when the interaction durations become finite. This issue is particularly important because microscopic
heat engines generally operate on timescales comparable
to their internal relaxation times and therefore rarely
reach complete equilibration during a cycle.
Their performance is consequently shaped by the interplay
between relaxation and operation times, making finite-time
effects unavoidable~\cite{Schmiedl_2007,Blickle2012}.

Recent developments in information thermodynamics
have further elucidated the connections between
heat engines and information engines through energy
and information flows in coupled
subsystems~\cite{Matthew2024}.
Universal performance constraints associated with
information flow have also been investigated for
bipartite systems~\cite{PhysRevResearch.5.043280,PhysRevE.110.034102}.
In view of these connections, a natural question
is to what extent the finite-time optimization
principles familiar from conventional thermal
machines also arise in autonomous information
engines with explicit information reservoirs,
where information itself functions as a
thermodynamic resource.
In this context, Chen \emph{et al.} recently
investigated the finite-time thermodynamics of the
original MR with simultaneous thermal contacts,
deriving bounds on entropy production and examining
the power--efficiency relations in the refrigerator
and erasure regimes~\cite{Chen2026}.

In the present work, we investigate a finite-time
extension of the sequential-contact equilibrium MR.
Unlike the simultaneous-contact model, the
sequential-contact formulation introduces an
additional degree of freedom through the relative
durations of the two thermal contacts, giving rise
to a distinct optimization problem associated with
the allocation of a fixed cycle time.
This formulation enables a systematic study of
refrigeration, erasure, and information dynamics
under finite-time operating conditions.
At the same time, the model remains analytically
tractable, allowing many of its finite-time
properties to be obtained explicitly.

The remainder of the paper is organized as follows.
We introduce the model in the next section.
In Sec.~\ref{sec:3a}, we derive the periodic steady
state of the demon under finite-time thermal contacts.
In Secs.~\ref{sec2_1} and \ref{sec3_c}, we analyze
the heat transfer and entropy changes, establish
the thermodynamic consistency of the device,
and characterize its operating regimes.
Sections~\ref{sec_3_3} and \ref{se_3_4} are devoted
to the finite-time performance and optimization
of the refrigerator and erasure regimes, respectively.
Finally, Sec.~\ref{sec3} presents a summary
and discussion of our main findings, along
with directions for future research.

\section{The Model}
\label{sec:model}
As in the equilibrium model \cite{PhysRevE.103.022131}, the device 
consists of a classical two-level system as the demon, a stream of binary 
bits acting as an information reservoir, and two 
thermal reservoirs at temperatures $T_h > T_c$. 
The demon has an up-state $u$ with 
energy $E_u$ and a down-state $ d$ with 
energy $E_d$, with energy gap $\Delta E \equiv 
E_u - E_d > 0$. We use units in which the Boltzmann 
constant $k_B = 1$. Each bit has two states, $0$ and $1$, with equal energies,
and no intrinsic transitions occur between them.
Successive incoming bits are independent and identically
distributed (i.i.d.), with probabilities $p_0$ and
$p_1=1-p_0$ for states $0$ and $1$, respectively.
Each incoming bit is statistically independent of the
demon before their interaction.

Each operating cycle consists of three steps as shown in Fig.~(\ref{fig:fig0}): 
\begin{figure}
\begin{center}
\includegraphics[width=1\columnwidth]{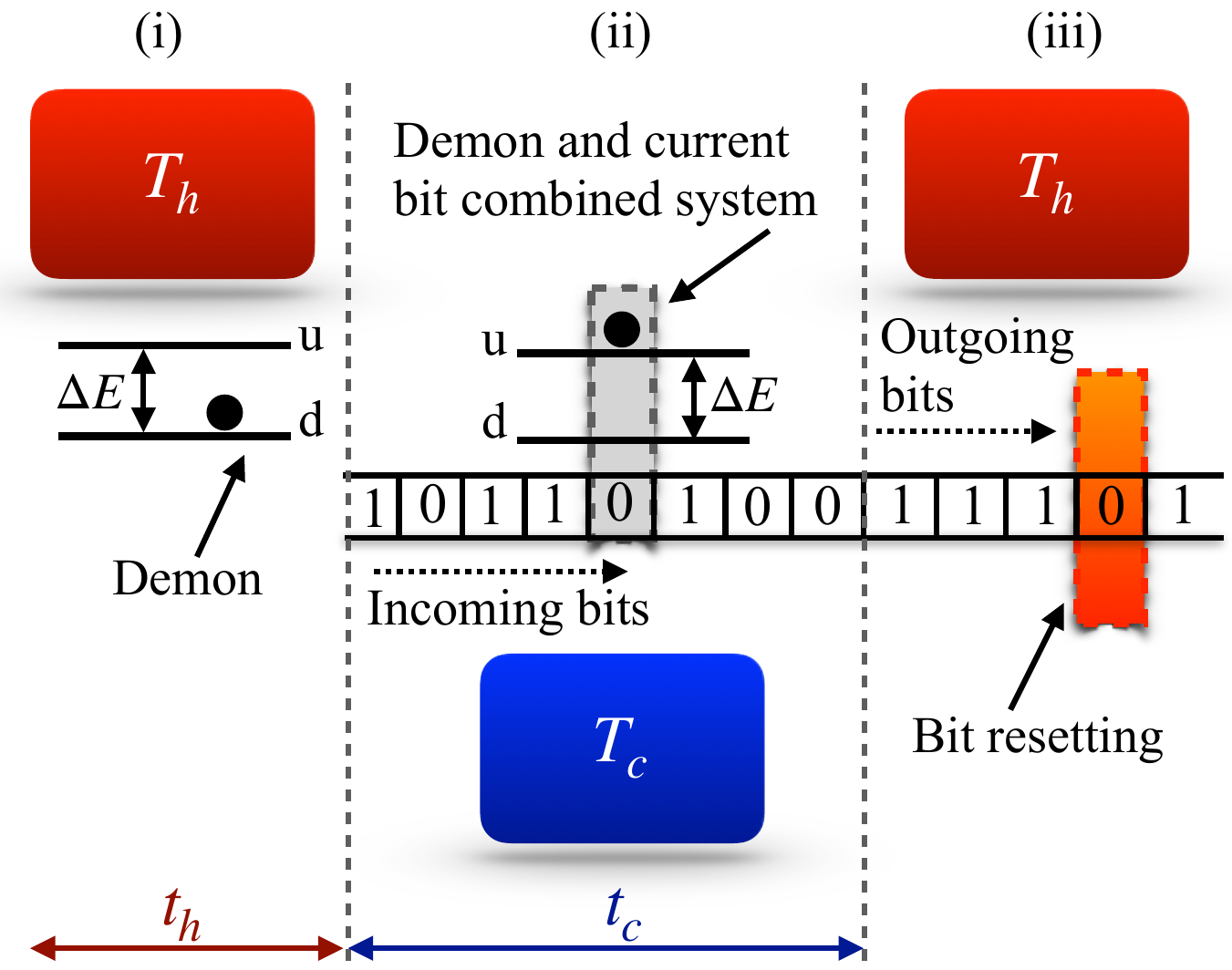}
\caption{Schematic illustration of the finite-time sequential-contact Maxwell refrigerator. Each cycle consists of three steps. In step (i), the demon interacts exclusively with the hot reservoir for a finite duration $t_h$. The energy spacing between the demon states is $\Delta E$. In step (ii), the demon--bit combined system interacts with the cold reservoir for a finite duration $t_c$. Of the four states of the combined system, transitions are allowed only between $0d$ and $1u$, with an energy difference $\Delta E$ between these states. In step (iii), the outgoing bit is decoupled from the
demon and individually reset in contact with the hot
reservoir to restore the input distribution $(p_0,p_1)$,
without exploiting correlations with the demon or
other bits.}
\label{fig:fig0}
\end{center}
\end{figure}
(i) Step 1 (Hot-reservoir contact): The demon alone 
is placed in contact with the hot reservoir at 
temperature $T_h$ for a finite duration $t_h$. 
The bit state is unchanged during this step. All 
transitions between $u$ and $d$ are permitted, with transition rates 
satisfying detailed balance at temperature $T_h$: $p_{u\to d}/p_{d\to u} 
= e^{\beta_h \Delta E}$,
where $\beta_h = 1/T_h$. The demon's state relaxes 
toward the hot-reservoir equilibrium distribution with 
characteristic timescale $\tau_h$. 

(ii) Step 2 (Cold-reservoir contact): The demon and 
the current bit are jointly placed in contact with 
the cold reservoir at temperature $T_c$ for a finite 
duration $t_c$. Transitions are restricted to 
the subspace $ 0d \leftrightarrow 1u$, where $0$ ($1$) denotes the bit state 
and $d$ ($u$) denotes the demon state. Thus, the transition $0d\rightarrow1u$ simultaneously changes the demon state from $d$ to $u$ and rewrites the bit from $0$ to $1$, while the reverse transition $1u\rightarrow0d$ changes the demon from $u$ to $d$ and rewrites the bit from $1$ to $0$. The transition 
rates satisfy detailed balance at temperature $T_c$:
$p_{1u\to 0d}/p_{0d\to 1u} 
= e^{\beta_c \Delta E}$,
where $\beta_c = 1/T_c$. Since only the combined states 
$ 0d$ and $ 1u$ participate in the cold-reservoir dynamics, the states $ 0u$ and $ 1d$ remain frozen during this step. The joint demon--bit system relaxes toward the restricted thermal equilibrium within this two-state subspace, with characteristic timescale $\tau_c$. 

(iii) Step 3 (Bit resetting): After the cold-reservoir
interaction, the current bit is decoupled from the
demon and individually reset in contact with the
hot reservoir to restore the input distribution
$(p_0,p_1)$. The resetting protocol does not depend
on the state of the demon or other bits and leaves
the reset bit uncorrelated with the demon.
We assume ideal individual-bit resetting and
neglect its duration in the operational cycle time.
The finite-time optimization therefore concerns
the two thermal contacts rather than an explicit
finite-time implementation of the resetting operation.
The demon--bit dynamics requires no measurement-based
feedback; the sequence of thermal contacts and the
resetting operation are prescribed as part of the
operating protocol.

% We characterize this operation by the minimum average
% work required under individual-bit control. This ideal
% work cost is used as a thermodynamic benchmark, while
% the resetting duration is neglected in the operational
% cycle time. The resulting performance measures therefore
% do not include finite-time losses associated with an
% explicit resetting implementation.

Since the interaction durations $t_h$ and 
$t_c$ are finite, the demon does not necessarily 
reach full thermal equilibrium with either reservoir. The degree of thermalization 
is controlled by the dimensionless ratios 
$t_h/\tau_h$ and $t_c/\tau_c$. In the 
limits $t_h/\tau_h \to \infty$ and 
$t_c/\tau_c \to \infty$, the hot-contact dynamics reaches thermal equilibrium and the cold-contact dynamics reaches its stationary state, thereby recovering the equilibrium MR model exactly. 

\section{Results and Analysis}
\label{sec2}
\label{Results}
After sufficiently many cycles, the device reaches a 
periodic steady state in which the demon's probability 
distribution at the end of each contact is 
independent of the cycle number. We first derive this periodic steady state, from which the thermodynamic observables can be obtained.

\subsection{Steady-state solution}\label{sec:3a}
Let $p_{\mathrm h}^{\mathrm{ss}}(u)$ and $p_{\mathrm c}^{\mathrm{ss}}(u)$
denote the periodic steady-state probabilities of
finding the demon in the up-state at the end of
the hot- and cold-reservoir contacts, respectively.
Correspondingly,
$p_{\mathrm h}^{\mathrm{ss}}(d)=1-p_{\mathrm h}^{\mathrm{ss}}(u)$ and
$p_{\mathrm c}^{\mathrm{ss}}(d)=1-p_{\mathrm c}^{\mathrm{ss}}(u)$.
For each contact, time is measured from the beginning
of that contact.

During the hot-reservoir interaction, the demon enters with distribution
$p_{\mathrm c}^{\mathrm{ss}}$
(from the previous cold reservoir interaction) and evolves toward the hot equilibrium distribution.

Thus,
\begin{equation}
\displaystyle
p_{\mathrm h}^{\mathrm{ss}}(u)
=
\sum_{X\in\{\mathrm u,\mathrm d\}}
\tilde{P_{\mathrm h}}
(u;t_h|X;0)
p_{\mathrm c}^{\mathrm{ss}}(X),
\label{eq:phss}
\end{equation}
where the propagator
$\tilde{P_\mathrm{h}}(X;t_2|X';t_1)$
denotes the conditional probability that the demon occupies state $X$ at time $t_2$, given that it occupied state $X'$ at time $t_1$ while evolving under hot reservoir interaction.

The propagator takes the relaxation form
\begin{equation}
\begin{split}
\tilde{P_\mathrm{h}}(X;t_2|X';t_1)
&=
p_\mathrm{h}^{\mathrm{eq}}(X)
\left(
1-e^{-(t_2-t_1)/\tau_\mathrm{h}}
\right)
\\
&\quad+
\delta_{XX'}
e^{-(t_2-t_1)/\tau_\mathrm{h}},
\end{split}
\label{eq:Pk}
\end{equation}
where
$\delta_{XX'}$
is the Kronecker delta and
$p_\mathrm{h}^{\mathrm{eq}}(X)$
is the equilibrium distribution of the demon when in contact with the hot reservoir. For $X = u$
\begin{equation}
p_k^{\mathrm{eq}}(u)
=
\frac{
e^{-\beta_k\Delta E/2}
}{
2\cosh(\beta_k\Delta E/2)
},
\end{equation}
and 
$p_k^{\mathrm{eq}}(d)
=
1-p_k^{\mathrm{eq}}(u)$, for any reservoir $k\in \{h,c\}$.
Substituting Eq.~(\ref{eq:Pk}) into Eq.~(\ref{eq:phss}), we obtain
\begin{equation}
p_{\mathrm h}^{\mathrm{ss}}(u)
=
p_{\mathrm h}^{\mathrm{eq}}(u)
+
\left[
p_{\mathrm c}^{\mathrm{ss}}(u)
-
p_{\mathrm h}^{\mathrm{eq}}(u)
\right]
e^{-t_h/\tau_{\mathrm h}},
\label{eq:phss_final}
\end{equation}
which reflects the incomplete relaxation of the demon during the finite-time hot-reservoir interaction. For $t_h \rightarrow \infty$, $p_{\mathrm h}^{\mathrm{ss}}(u) \rightarrow p_\mathrm h^{\mathrm{eq}}(u)$, such that the demon completely forgets about the previous cold reservoir interaction.

During the cold-reservoir interaction, the demon enters with distribution
$p_{\mathrm h}^{\mathrm{ss}}$ from the hot reservoir interaction. 
The steady-state probability of the demon at the end of the cold interaction can be written as 
\begin{equation}
p_{\mathrm c}^{\mathrm{ss}}(u)
=
\sum_{X\in\{\mathrm u,\mathrm d\}}
\sum_{b\in\{0,1\}}
\tilde{P_{\mathrm c}}
(u;t_c|X,b;0)
p_{\mathrm h}^{\mathrm{ss}}(X)
p_b,
\label{eq:pcss_t}
\end{equation}
where $p_b$ is the incoming-bit probability.
The propagator
$\tilde{P_{\mathrm c}}(u;t_2|X,b;t_1)$
denotes the conditional probability that the demon occupies the up-state at time $t_2$, given that the joint demon--bit system initially occupies state $(X,b)$ at time $t_1$, while evolving under cold reservoir interaction.

Since transitions under the cold reservoir are restricted to the 
$0\mathrm{d}\leftrightarrow 1\mathrm{u}$ subspace, the conditional 
probability $\tilde{P_{\mathrm{c}}}(u;t_2\mid X,b;t_1)$ depends on the 
combined demon--bit state $(X,b)$ and takes the form
\begin{equation}
\begin{aligned}
&\widetilde{P}_{\mathrm c}(u;t_2\mid X,b;t_1)
\\
&\quad =
\begin{cases}
1,
& (X,b)=(u,0),\\
1-p_{\mathrm c}^{\mathrm{eq}}(d)
\left(1-e^{-(t_2-t_1)/\tau_c}\right),
& (X,b)=(u,1),\\
p_{\mathrm c}^{\mathrm{eq}}(u)
\left(1-e^{-(t_2-t_1)/\tau_c}\right),
& (X,b)=(d,0),\\
0,
& (X,b)=(d,1).
\end{cases}
\end{aligned}
\label{eq:Pc}
\end{equation}

Using Eq.~(\ref{eq:phss_final}) and Eq.~(\ref{eq:Pc}) in Eq.~(\ref{eq:pcss_t}) and solving the resulting self-consistent relation for $p_{\mathrm c}^{\mathrm{ss}}(u)$, we obtain
\begin{subequations}
\label{eq:pcss}
\begin{equation}
\begin{split}
p_{\mathrm c}^{\mathrm{ss}}(u)
=
\frac{1}{\Gamma}
\Bigg\{
&
\pi_{\mathrm h}\xi_h
\Bigl[
p_0
+
p_1
(1-\xi_c+\pi_{\mathrm c}\xi_c)
\Bigr]
\\
&
+
p_0\pi_{\mathrm c}\xi_c
\Bigl[
(1-\pi_{\mathrm h})+(1 - \xi_h) \pi_{\mathrm h}
\Bigr]
\Bigg\},
\end{split}
\end{equation}
with
\begin{equation}
\Gamma
=
1-(1-\xi_h)
\Bigl[
p_0
-
p_0\pi_{\mathrm c} \xi_c
+
p_1
(1-\xi_c+\pi_{\mathrm c} \xi_c)
\Bigr],
\end{equation}
\end{subequations}
where,
\begin{subequations}
\label{eq:AB}
\begin{equation}
\xi_h=1-e^{-t_h/\tau_h},
\qquad
\xi_c=1-e^{-t_c/\tau_\mathrm{c}},
\end{equation}
\begin{equation}
\pi_{\mathrm h}\equiv p_\mathrm{h}^{\mathrm{eq}}(u),
\qquad
\pi_{\mathrm c}\equiv p_\mathrm{c}^{\mathrm{eq}}(u).
\end{equation}
\end{subequations}
Equation~(\ref{eq:pcss}) gives the exact periodic steady-state probability of finding the demon in the up-state after the cold-reservoir contact. The corresponding probability after the hot-reservoir contact then follows from Eq.~(\ref{eq:phss_final}). These two quantities completely characterize the periodic steady state of the demon. Throughout the remainder of the paper, we use the notation introduced in Eq.~(\ref{eq:AB}) for compactness. Additional details concerning Eq.~(\ref{eq:Pc}) and the derivation of Eq.~(\ref{eq:pcss}) are given in Appendix~\ref{appendixA}.

% Insert Eq. (pcss)

% \begin{equation}
% P_{\mathrm c}(u;t|X,b;0)
% =
% \begin{cases}
% 1,
% &
% (X,b)=(\mathrm u,0),
% \\[6pt]
% p_{\mathrm c}^{\mathrm{eq}}(u)
% +
% \left(
% 1-p_{\mathrm c}^{\mathrm{eq}}(u)
% \right)
% e^{-t/\tau_{\mathrm c}},
% &
% (X,b)=(\mathrm u,1),
% \\[6pt]
% p_{\mathrm c}^{\mathrm{eq}}(u)
% \left(
% 1-e^{-t/\tau_{\mathrm c}}
% \right),
% &
% (X,b)=(\mathrm d,0),
% \\[6pt]
% 0,
% &
% (X,b)=(\mathrm d,1).
% \end{cases}
% \label{eq:Pc}
% \end{equation}

\subsection{Average heat transfer}
\label{sec2_1}
A central quantity in the thermodynamic analysis of the MR is the average heat transferred between the thermal reservoirs. During the cold-reservoir interaction, each transition  $0\mathrm d \to 1\mathrm u$ absorbs an energy $\Delta E$ from the cold reservoir, whereas the reverse transition $1\mathrm u \to 0\mathrm d$ releases the same amount of energy back to the reservoir. Consequently, the average heat transfer is determined by the net transition current between these two processes.

In the periodic steady state, the demon has no net energy change over a cycle. Excluding the resetting step, the heat absorbed from the cold reservoir therefore equals the heat delivered to the hot reservoir, and the signed heat transferred per cycle is

\begin{equation}
Q=\Phi\,\Delta E,
\label{eq:Q}
\end{equation}

where

\begin{equation}
\Phi\equiv p_1'-p_1
\label{eq:phi1}
\end{equation}
is the net bit current per cycle, representing the net increase in the occurrence of $1$'s in the outgoing stream of bits relative to the incoming stream. Here $p_1'$ denotes the probability of observing bit value $1$ in the outgoing stream.
To evaluate the heat transfer, it is therefore sufficient to determine the probability distribution of the outgoing bits. 

\subsubsection{Statistics of the outgoing bits}\label{sec3:B-1}

We now determine the probability $p_1'$ of observing a $1$ in the outgoing stream of bits.
Since the outgoing bit is generated during the cold-reservoir interaction, its statistics depend on the periodic steady-state distribution of the demon after completion of the hot interaction.
From the restricted transition
$
0\mathrm d\leftrightarrow1\mathrm u,
$
the outgoing bit can end in state $1$ through three mutually exclusive processes:
(i) an incoming $0$ with the demon initially in state $d$ is found in the combined state $1\mathrm u$ at the end of the cold contact. The probability for the event is $p_0\,
p_{\mathrm h}^{\mathrm{ss}}(d)\,
\pi_c\,\xi_c$.
(ii) an incoming $1$ with the demon initially in state $u$ is found in the same combined state at the end of the cold contact. The probability for this event is $p_1\,
p_{\mathrm h}^{\mathrm{ss}}(u)
\left(
1-(1-\pi_c)\xi_c
\right)$.
(iii) an incoming $1$ with the demon initially in state $d$, which also remains unchanged since no transition is allowed. The probability for this event is $p_1\,
p_{\mathrm h}^{\mathrm{ss}}(d)$.

Summing the above probabilities, we obtain the
probability $p_1'$ that the outgoing bit is in state $1$:
\begin{equation}
\begin{split}
p_1'
=
&
p_0\,
p_{\mathrm h}^{\mathrm{ss}}(d)\,
\pi_c\,\xi_c
\\
&
+
p_1\,
p_{\mathrm h}^{\mathrm{ss}}(u)
\left(
1-(1-\pi_c)\xi_c
\right)
\\
&
+
p_1\,
p_{\mathrm h}^{\mathrm{ss}}(d).
\end{split}
\label{eq:p1out}
\end{equation}
Substituting Eq.~(\ref{eq:p1out}) together with the steady-state probabilities obtained in Sec.~\ref{sec:3a} into Eq.~(\ref{eq:phi1}) yields the exact expression for the net bit current, $\Phi$.
% \begin{equation}
% \begin{split}
% \Phi
% =
% \xi_c
% \Bigl\{
% &
% p_0\pi_c
% \left[
% (1-\pi_h)
% +
% 1 - \xi_h
% (\pi_h-p_{\mathrm c}^{\mathrm{ss}}(u))
% \right]
% \\
% &
% -
% p_1(1-\pi_c)
% \left[
% \pi_h
% +
% 1 - \xi_h
% (p_{\mathrm c}^{\mathrm{ss}}(u)-\pi_h)
% \right]
% \Bigr\}.
% \end{split}
% \label{eq:phi2}
% \end{equation}
\subsubsection{Parametrization of $\Phi$}
\label{sec3:B-2}
The dynamics of the device is governed by several parameters: the inverse temperatures of the hot and cold reservoirs, $\beta_\mathrm h$ and $\beta_\mathrm c$, the demon energy spacing $\Delta E$, the incoming bit probabilities $p_0$ and $p_1$, the interaction durations $t_h$ and $t_c$, and the corresponding relaxation time scales $\tau_\mathrm h$ and $\tau_\mathrm c$. Although the parameter space is large, the structure of the net bit current becomes considerably more transparent when expressed in terms of suitable combinations of these parameters.
Such a parametrization makes the underlying physical contributions more transparent and proves useful for identifying the operational regimes and analysing their performance in the later sections.

As in the previous MR models, we introduce the
information bias of the incoming bits,
\begin{equation}
\delta\equiv p_0-p_1=2p_0-1,
\label{eq:input_bias}
\end{equation}
the thermal parameters
\begin{equation}
\sigma\equiv\tanh(\beta_h\Delta E/2),
\qquad
\omega\equiv\tanh(\beta_c\Delta E/2),
\label{eq:thermal_parameters}
\end{equation}
and the thermodynamic bias
\begin{equation}
\epsilon\equiv\frac{\omega-\sigma}{1-\omega\sigma},
\label{eq:thermal_bias}
\end{equation}
arising from the temperature difference between the reservoirs.
Using these parameters, the net bit current can be written in the exact factorized form
\begin{subequations}
\label{eq:Phi2}
\begin{equation}
\Phi
=
\frac{\delta-\epsilon}{2}
\,
G(\xi_h,\xi_c,\sigma,\omega,\delta),
\end{equation}
where
\begin{equation}
    G = \frac{
\xi_c\xi_h(1-\sigma\omega)
}{
2\xi_h
+
\xi_c(1 - \xi_h)(1-\delta\omega)
}.
\label{Eq:G}
\end{equation}
\end{subequations}
The derivation of Eq.~(\ref{eq:Phi2}) is provided in Appendix~\ref{appendixB}. 

Throughout the remainder of this work, we choose units such that $\Delta E=1$, thereby measuring all energies in units of the demon level spacing. In these units, Eq.~(\ref{eq:Q}) reduces to $Q=\Phi$, so that $\Phi$ can be interpreted directly as the average heat transferred per cycle. We also assume equal relaxation times,
$\tau_h=\tau_c\equiv\tau$, and measure all times
in units of $\tau$, so that
$\tau_h=\tau_c=1$. 
Equation~(\ref{eq:Phi2}) shows that the sign of the net bit current is entirely determined by the prefactor $(\delta-\epsilon)$, which captures the competition between the informational bias $\delta$ and the thermodynamic bias $\epsilon$. This follows because the remaining factor $G$ is strictly positive for all $\xi_h,\xi_c\in(0,1)$, $\sigma,\omega\in(0,1)$, 
provided $\xi_h > 0$ and $\xi_c > 0$, i.e.\ for any finite interaction 
durations $t_h > 0$ and $t_c > 0$.

For $\delta>\epsilon$, heat is transferred on average from the cold reservoir to the hot reservoir ($\Phi>0$). The condition $\delta=\epsilon$ defines a special operating point at which these two competing tendencies exactly balance, resulting in zero net heat transfer ($\Phi=0$). For $\delta<\epsilon$, the thermodynamic bias dominates and heat flows on average in the direction of the thermal gradient ($\Phi<0$).

In the limit $\xi_h\rightarrow1$ (corresponding to $t_\mathrm h \rightarrow \infty$) and $\xi_c\rightarrow1$ (corresponding to $t_c \rightarrow \infty$), the demon fully equilibrates with the hot reservoir before each cold interaction, while the cold-reservoir dynamics reaches its stationary limit within the restricted transition subspace. In this limit, Eq.~(\ref{eq:Phi2}) reduces to
$\Phi^{\mathrm{eq}}=(\delta-\epsilon)(1-\sigma\omega)/4$,
which coincides with the result of the equilibrium MR model~\cite{PhysRevE.103.022131}.
Since the second term in the denominator of $G$
in Eq.~(\ref{Eq:G}) is non-negative, the denominator
is bounded from below by $2\xi_h$.
Consequently, using $\xi_c\leq1$, we obtain
\begin{equation}
0\leq G
\leq\frac{\xi_c(1-\sigma\omega)}{2}
\leq\frac{1-\sigma\omega}{2}
=G^{\mathrm{eq}}.
\end{equation}
Equation~(\ref{eq:Phi2}) therefore yields
\begin{equation}
0 \leq |\Phi| \leq |\Phi^{\mathrm{eq}}|,
\end{equation}
For $\delta\ne\epsilon$, the lower bound is reached when one thermal contact vanishes, and the upper bound is approached in the equilibrium-contact limit. At $\delta=\epsilon$, both currents vanish for any contact durations. Finite interaction times therefore suppress the magnitude of the heat transfer relative to the equilibrium limits.

\subsection{Entropy production and regimes of operation}
\label{sec3_c}

The apparent violation of the second law arising from the transfer of heat from the cold reservoir to the hot reservoir is resolved once the entropy change of the information reservoir is taken into account. In addition to the direction of heat flow, the entropy changes of the thermal and information reservoirs are also required to clearly identify the different operational regimes of the device.

Since the demon operates in a periodic steady state,
its probability distribution is identical at the
beginning and end of each cycle. Consequently,
the demon's entropy has no net change over a cycle.
The entropy change of the thermal reservoirs is determined by the heat exchanged with the hot and cold reservoirs excluding bit resetting. Using the convention introduced earlier, the entropy change of the thermal reservoirs per cycle is therefore 
\begin{equation}
\Delta S_{\mathrm{res}}
=
\Phi
(\beta_\mathrm h-\beta_\mathrm c).
\label{sres}
\end{equation}

To characterize the information processing during
these contacts, we consider the change in the
single-bit Shannon entropy of the information reservoir.
Let $p_b$ and $p'_b$, with $b\in\{0,1\}$, denote the
probabilities of the incoming bit and the outgoing
bit immediately after the cold-reservoir contact,
respectively. The corresponding single-bit Shannon
entropies are \cite{cover1999elements}
\begin{equation}
H_{\mathrm{in}}
=
-\sum_{b=0}^{1}p_b\ln p_b,
\qquad
H_{\mathrm{out}}
=
-\sum_{b=0}^{1}p'_b\ln p'_b.
\label{eq:bit_entropies}
\end{equation}
The change in the Shannon entropy is therefore
\begin{equation}
\Delta S_{\mathrm{bit}}
=
H_{\mathrm{out}}-H_{\mathrm{in}}
=
-\sum_{b=0}^{1}p'_b\ln p'_b
+\sum_{b=0}^{1}p_b\ln p_b.
\label{eq:deltaSI}
\end{equation}
A positive value of $\Delta S_{\mathrm{bit}}$ indicates information
writing to the bit stream, whereas a negative value
indicates information erasure. More precisely, $\Delta S_{\mathrm{bit}}$
refers to the change in the Shannon entropy of the
marginal distribution of each bit and does not
include correlations among successive outgoing bits.

\subsubsection{Total entropy change}

Under ideal individual-bit resetting, the entropy
change of the hot reservoir during resetting is
$\Delta S_{\mathrm{bit}}$.
Since the demon and bit return to their initial
marginal distributions and are uncorrelated both
at the beginning and at the end of the complete
cycle, their joint entropy remains unchanged.
The total entropy production over the complete
cycle is therefore
\begin{equation}
    \Delta S_{\mathrm{tot}}
    =\Delta S_{\mathrm{bit}}
    +\Delta S_{\mathrm{res}}\geq 0.
\end{equation}
The result can be written as
\begin{eqnarray}
\Delta S_{\mathrm{tot}} &=& \frac{1 - \delta}{2}
\ln\frac{1 - \delta}{1 - \delta + 2 \Phi}
+
\frac{1 + \delta}{2}
\ln\frac{1 + \delta}{1 + \delta - 2 \Phi}
\nonumber\\
&+&
\Phi
\ln\frac{(1 + \delta - 2\Phi)(1 - \epsilon)}
{(1 - \delta + 2 \Phi)(1 + \epsilon)},
\label{stot}
\end{eqnarray}
where we have used
$p_1' = p_1+\Phi$,
$p_0'=1-p_1'$,
$p_1=1-p_0$,
and
$p_0=(1+\delta)/2$.
In the limit $\xi_h\rightarrow1$ and $\xi_c\rightarrow1$, corresponding to infinitely long interaction durations with the hot and cold reservoirs, the positivity of Eq.~(\ref{stot}) was established analytically in the equilibrium MR model. More generally, the positivity of $\Delta S_{\mathrm{tot}}$ can be established analytically even when the interaction durations are finite.

The first two terms in Eq.~(\ref{stot}) constitute the
Kullback--Leibler divergence
$D_{\mathrm{KL}}(p\Vert p')\geq 0$.
For the third term, the difference between the numerator
and denominator of the logarithm's argument is
\begin{equation}
    2(\delta-\epsilon-2\Phi)
    =4\frac{1-G}{G}\Phi,
\end{equation}
where Eq.~(\ref{eq:Phi2}) has been used.
Since $0<G<1$, the logarithm and $\Phi$ have the
same sign (or both vanish), so their product is
non-negative.
Consequently, $\Delta S_{\mathrm{tot}}\geq 0$.
\begin{figure}
\includegraphics[width=1\columnwidth]{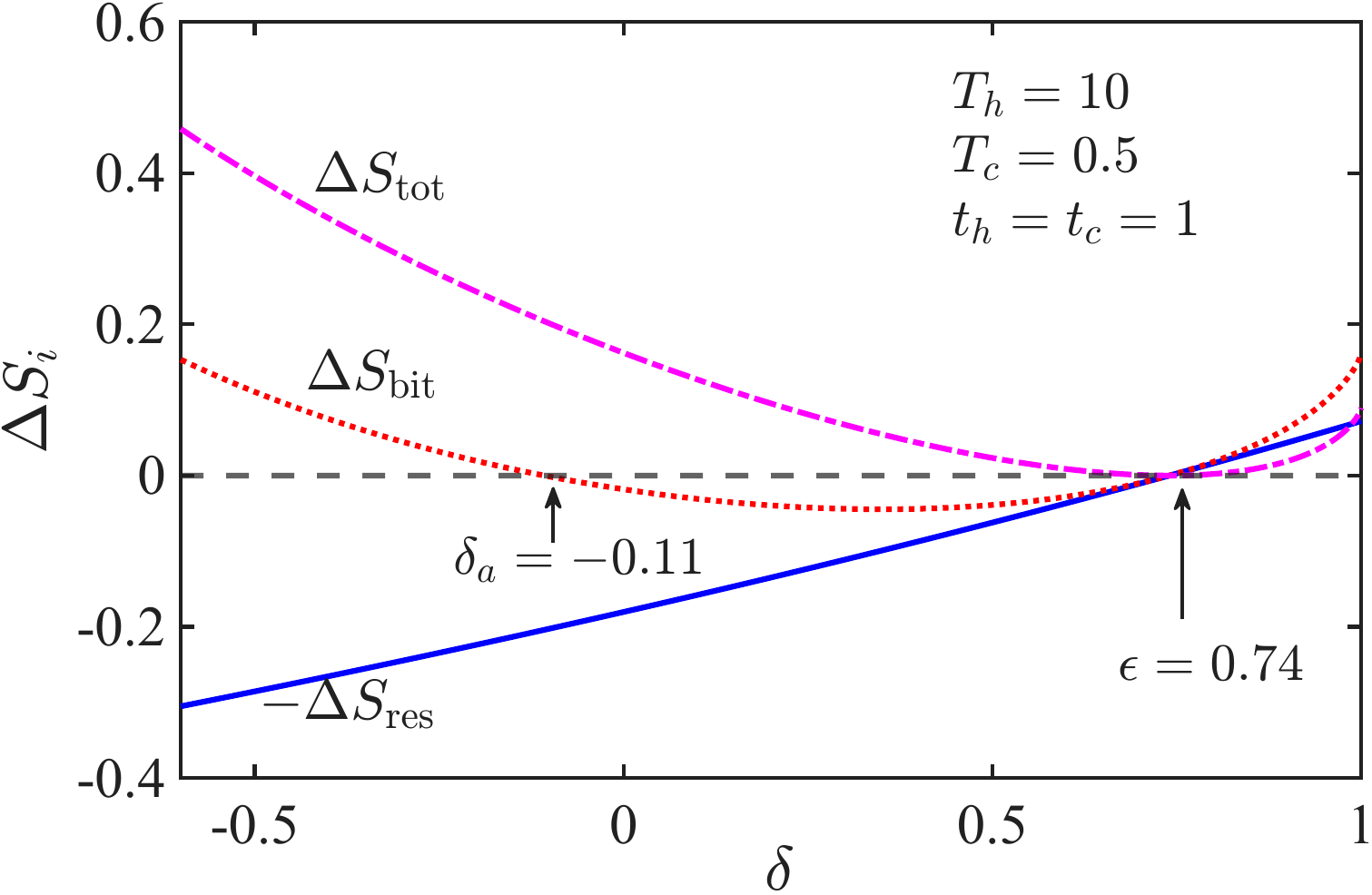}
\caption{\label{fig:fig2}
Various entropy contributions as functions of $\delta$ for
$T_c=0.5$, $T_h=10$, and
$t_h=t_c=1$.
The horizontal dashed line indicates zero.
The total entropy production satisfies
$\Delta S_{\mathrm{tot}}=\Delta S_{\mathrm{bit}}+\Delta S_{\mathrm{res}}\ge0$
throughout the parameter range. The point
$\delta=\epsilon$ corresponds to a reversible cycle for which
$\Phi=0$ and
$\Delta S_{\mathrm{tot}}=0$.
For $\delta>\epsilon$, the device operates as a refrigerator,
while for
$\delta_a<\delta<\epsilon$
the information entropy decreases
($\Delta S_{\mathrm{bit}}<0$),
corresponding to the erasure regime.
}
\end{figure}
\subsubsection{Regimes of operation}

Figure~(\ref{fig:fig2}) shows the single-bit entropy
change $\Delta S_{\mathrm{bit}}$, the reservoir
entropy contribution $-\Delta S_{\mathrm{res}}$,
and the total entropy production
$\Delta S_{\mathrm{tot}}$ as functions of the
incoming-bit bias $\delta$.
The signs of the entropy contributions allow us
to distinguish the different operating regimes
of the device.
As in previous MR models, the condition
$\delta=\epsilon$ corresponds to a reversible
operating point at which both the heat transfer
and the total entropy production vanish, i.e.,
$\Phi=0$ and $\Delta S_{\mathrm{tot}}=0$. The parameter space is therefore divided into three distinct regimes: (i) the refrigerator regime ($\delta>\epsilon$), where heat is transferred on average from the cold reservoir to the hot reservoir ($\Phi>0$) at the expense of increasing the single-bit entropy; (ii) the erasure regime ($\delta_a<\delta<\epsilon$), where the single-bit entropy is reduced while heat flows in the direction of the thermal gradient ($\Phi<0$); and (iii) a third regime ($\delta<\delta_a$) in which the device performs neither refrigeration nor information erasure. The corresponding signs of $-\Delta S_{\mathrm{res}}$ and $\Delta S_{\mathrm{bit}}$ are evident from Fig.~(\ref{fig:fig2}). Thus, finite interaction times do not alter the qualitative structure of the operating regimes.

The principal effect of finite interaction durations is quantitative rather than qualitative. While the location of the reversible point remains fixed at $\delta=\epsilon$, the nontrivial root $\delta_a$ of $\Delta S_{\mathrm{bit}}=0$ depends on the interaction durations through the finite-time dynamics. Consequently, the extent of the erasure regime varies with $t_h$ and $t_c$. Although the present model differs from the original MR, the dependence of the erasure boundary on the interaction duration is qualitatively similar to that reported in the original MR model ~\cite{Mandal2013a}. Since the primary focus of the present work is the thermodynamic performance of the device under sequential finite-time contacts, we do not pursue a detailed analysis of these phase-boundary shifts explicitly. Instead, in the following sections, we investigate the thermodynamic performance of the device in the refrigerator and erasure regimes and examine the influence of finite interaction durations on the corresponding performance measures.

\subsection{Performance analysis: Refrigerator mode}
\label{sec_3_3}

To investigate the finite-time performance of the device, it is useful to consider a fixed total cycle duration. From an experimental perspective, the total time available for one operating cycle is often constrained, while the durations of the hot- and cold-reservoir contacts can be adjusted. The relevant question is therefore not only how long the system interacts with each reservoir, but also how the available cycle time should be distributed between the two interactions.
Accordingly, we consider a fixed cycle time
\begin{equation}
\mathcal{T}=t_h+t_c,
\label{eq:cycle_t}
\end{equation}
and vary the individual interaction durations while keeping $\mathcal{T}$ constant. Increasing the interaction time with one reservoir necessarily reduces the time available for interaction with the other reservoir, leading to a competition between the two thermalization processes.

To characterize this competition, we introduce the dimensionless time-allocation parameter
\begin{equation}
r=\frac{t_c}{\mathcal{T}},
\end{equation}
such that
\begin{equation}
t_c=r\mathcal{T},
\qquad
t_h=(1-r)\mathcal{T},
\end{equation}
with $0<r<1$.
The parameter $r$ represents the fraction of the total cycle time allocated to the cold-reservoir interaction. The limits $r\rightarrow0$ and $r\rightarrow1$ correspond to cycles dominated by the hot- and cold-reservoir contacts, respectively. This parametrization allows the finite-time behavior of the device to be described in terms of a single physically meaningful variable while maintaining a fixed operating cycle duration. We adopt this parametrization throughout the remainder of the paper. In the following, we examine how the performance of the refrigerator depends on the distribution of the available cycle time between the two thermal contacts.

\subsubsection{Exact optimal allocation of the cycle time}
\label{sec:exact_allocation}

For fixed reservoir temperatures and incoming-bit bias,
the dependence of the average heat transfer on the thermal contact durations
is contained entirely in the factor $G$ of Eq.~(\ref{eq:Phi2}).
Thus, maximizing $G$ maximizes the heat transfer
in the refrigerator regime, $\delta>\epsilon$.

Under the assumption $\tau_h=\tau_c=1$, the constraint
$t_h+t_c=\mathcal T$ allows this optimization
to be performed exactly. We introduce
\begin{equation}
x\equiv e^{-t_c}=1-\xi_c,
\qquad
\chi\equiv e^{-\mathcal T},
\label{eq:allocation_variables}
\end{equation}
so that $1 - \xi_h=\chi/x$ and $\chi<x<1$.
Equation~(\ref{Eq:G}) becomes
\begin{equation}
G(x)
=
\frac{(1-\sigma\omega)(1-x)(x-\chi)}
     {2(x-\chi)+\chi(1-x)(1-\delta\omega)}.
\label{eq:G_fixed_time}
\end{equation}
The condition $\partial G/\partial x=0$ reduces to
a quadratic equation. Its unique solution in the
physical interval is
\begin{equation}
x^*
=
\frac{2\chi+\sqrt{2\chi(1-\delta\omega)}}
     {2+\sqrt{2\chi(1-\delta\omega)}}.
\label{eq:x_optimal}
\end{equation}
Since $G$ is positive inside this interval and
vanishes at both endpoints, this stationary point
is the global maximum.

The optimal contact durations and time-allocation
parameter are therefore
\begin{equation}
t_c^*=-\ln x^*,
\qquad
t_h^*=\mathcal T+\ln x^*,
\qquad
r^*=-\frac{\ln x^*}{\mathcal T}.
\label{eq:exact_optimal_times}
\end{equation}
Equations~(\ref{eq:x_optimal}) and (\ref{eq:exact_optimal_times}) show that, for fixed $\delta$ and $\mathcal T$, the optimal
allocation depends on the cold-reservoir parameter
$\omega$ but is independent of the hot-reservoir
parameter $\sigma$. This independence holds for
arbitrary cycle durations.

Substituting Eq.~(\ref{eq:x_optimal}) into
Eq.~(\ref{eq:G_fixed_time}) gives
\begin{equation}
G^*
=
\frac{2(1-\sigma\omega)(1-\chi)}
     {\left[2+\sqrt{2\chi(1-\delta\omega)}\right]^2}.
\label{eq:G_optimal_exact}
\end{equation}
The average heat transfer at this allocation is
\begin{equation}
\Phi^*
=
\frac{(\delta-\epsilon)(1-\sigma\omega)(1-\chi)}
     {\left[2+\sqrt{2\chi(1-\delta\omega)}\right]^2}.
\label{eq:Phi_optimal_exact}
\end{equation}
Details of the optimization are provided in
Appendix~\ref{app:exact_allocation}.

\subsubsection{Cooling power}

While the amount of heat transferred per cycle is an important performance measure, finite-time thermodynamics is primarily concerned with the rate at which useful thermodynamic tasks are performed. For a refrigerator, this naturally leads to the consideration of the cooling power, which quantifies the amount of heat extracted from the cold reservoir per unit time.
In the refrigerator regime ($\delta>\epsilon$), the average heat transferred from the cold reservoir during one cycle is $\Phi$. The corresponding cooling power is therefore defined as
\begin{equation}
\Theta_C=\frac{\Phi}{\mathcal{T}}.
\end{equation}

 In the refrigerator regime, increasing $\delta$
at fixed thermal-contact durations increases the
prefactor $(\delta-\epsilon)$ in Eq.~(\ref{eq:Phi2})
and decreases the denominator of $G$ in
Eq.~(\ref{Eq:G}), thereby increasing $G$.
Consequently, $\Phi$ increases monotonically
with the incoming-bit bias and attains its
maximum at $\delta=1$.
This choice therefore corresponds to the
maximum cooling-per-cycle (CPC) condition. At this condition, 
Eq.~(\ref{eq:Phi_optimal_exact}) gives the exact
maximum cooling power
\begin{equation}
\Theta_C^{\max}(\mathcal T)
=
\frac{(1+\sigma)(1-\omega)(1-e^{-\mathcal T})}
     {\mathcal T
      \left[2+\sqrt{2e^{-\mathcal T}(1-\omega)}\right]^2},
\label{eq:cooling_power_exact}
\end{equation}
where we have used
$(1-\epsilon)(1-\sigma\omega)
=(1+\sigma)(1-\omega)$.

At fixed $r\in(0,1)$ and $\delta>\epsilon$, the cooling
power decreases monotonically with the cycle duration,
\begin{equation}
\left.\frac{\partial\Theta_C}{\partial\mathcal T}\right|_{r,\delta}<0.
\label{eq:fixed_allocation_power_monotonic}
\end{equation}
This property holds before optimization over either $r$
or $\delta$. It follows that the maximum cooling power
also decreases strictly with the total cycle duration,
\begin{equation}
\frac{d\Theta_C^{\max}}{d\mathcal T}<0.
\label{eq:optimal_power_monotonic}
\end{equation}
Its largest value is therefore approached in the
short-cycle-time limit. A proof is given in
Appendix~\ref{app:exact_allocation}.

Figure~(\ref{fig:fig3}) shows the cooling power
as a function of $r$ for several cycle durations
at the maximum CPC condition.
\begin{figure}
    %\centering
    \subfloat[]{\includegraphics[width=1\columnwidth]{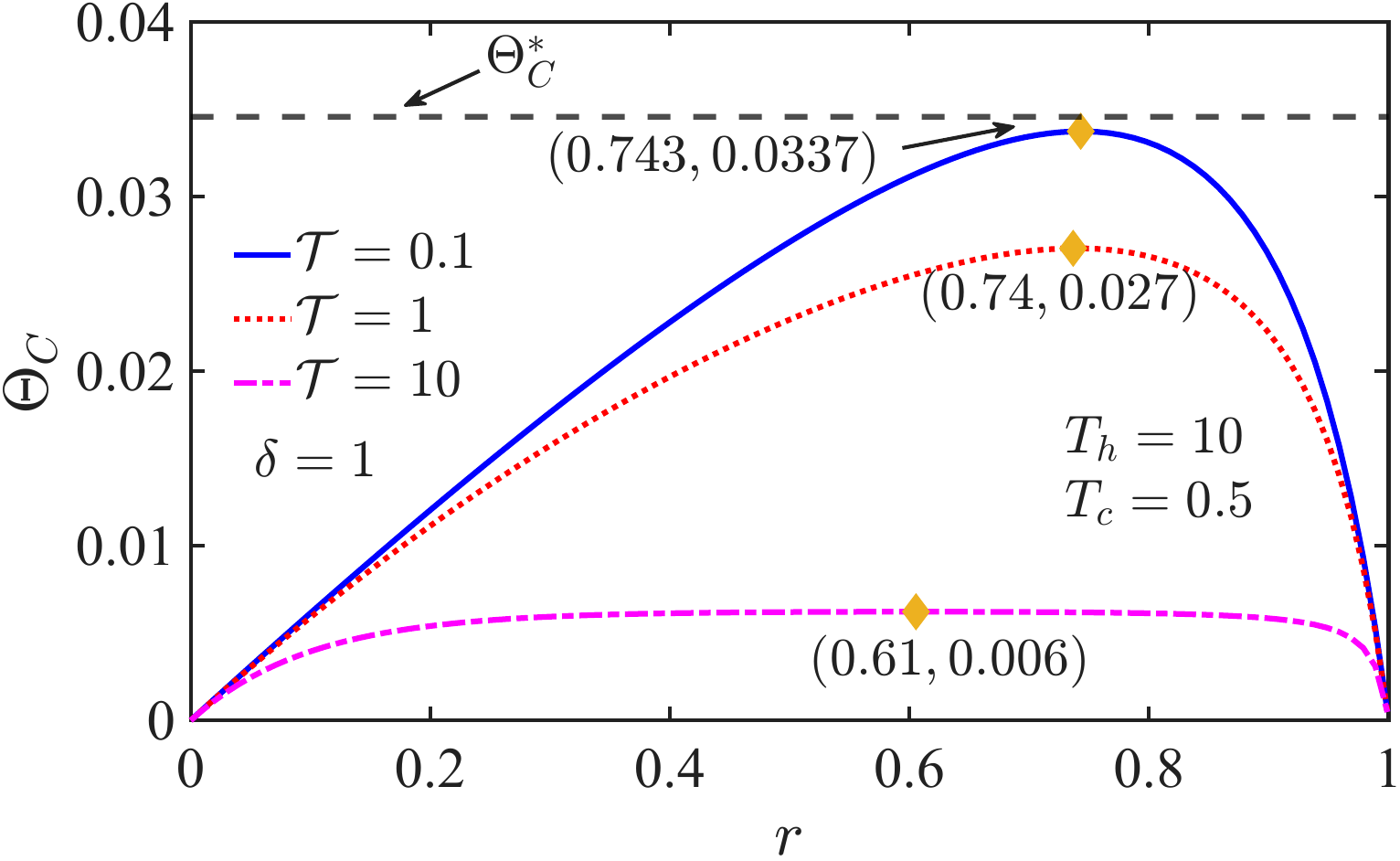}\label{fig:fig3}}\\
    \subfloat[]{\includegraphics[width=1\columnwidth]{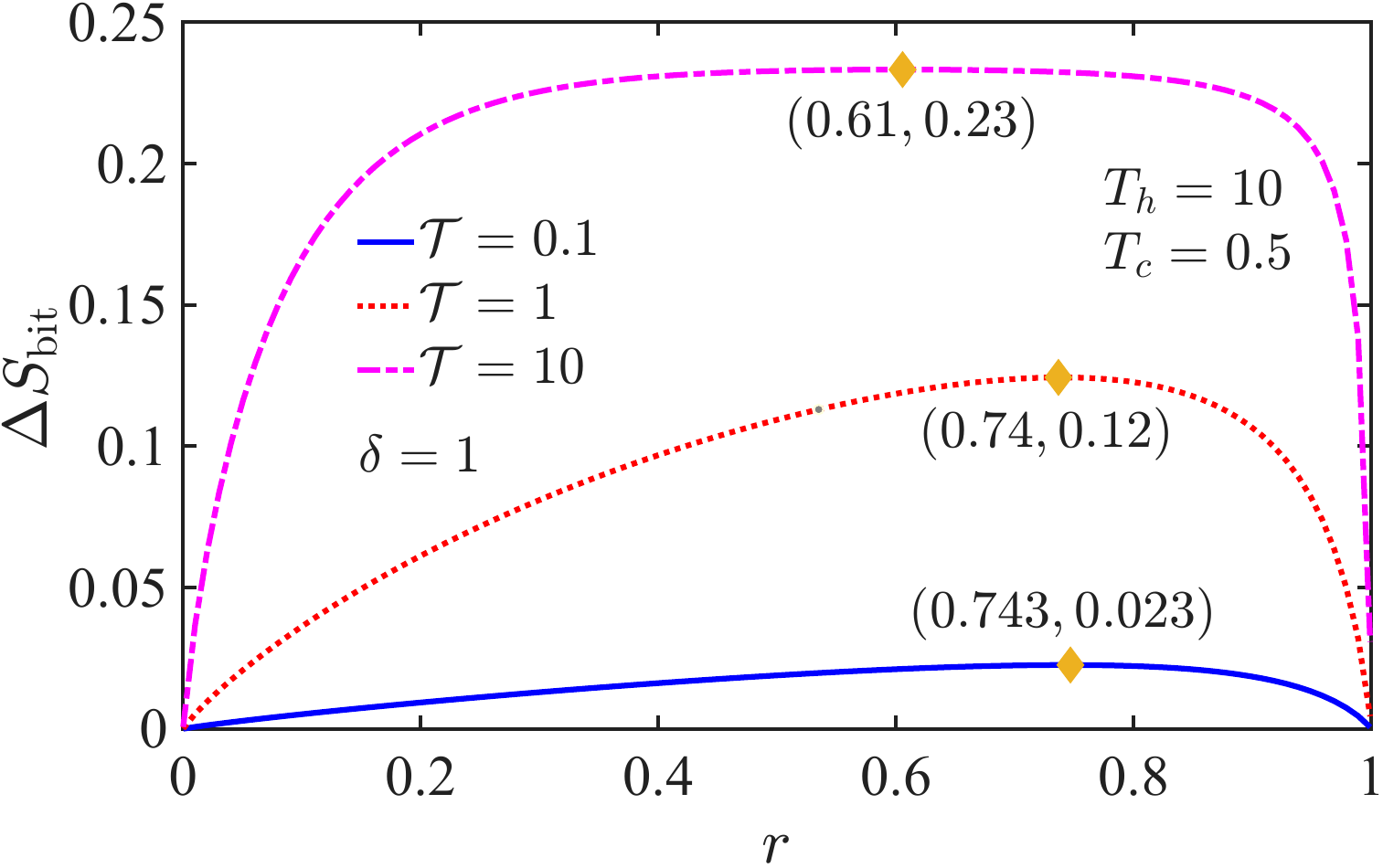}\label{fig:fig4}}
    \caption{\textbf{(a)} Cooling power $\Theta_C$ has a nonmonotonic dependence on the time-allocation parameter $r$ 
    at the maximum CPC condition ($\delta = 1$). The dashed horizontal line represents $\Theta_C^*$, which is the value of maximum cooling power in the short-cycle-time limit. \textbf{(b)} The change in entropy in the information reservoir $\Delta S_{\mathrm{bit}}$ has a non-monotonic 
    dependence on $r$. Each curve corresponds to a different value of the total cycle time $\mathcal{T}$. The yellow diamonds mark the coincident optimal allocations for cooling power and single-bit entropy increase.}
    \label{fig:power_info}
\end{figure}
The nonmonotonic dependence of the cooling power on $r$ reflects the competition between the two thermal contacts.
\begin{figure}
\subfloat[]{
\includegraphics[width=1\columnwidth]{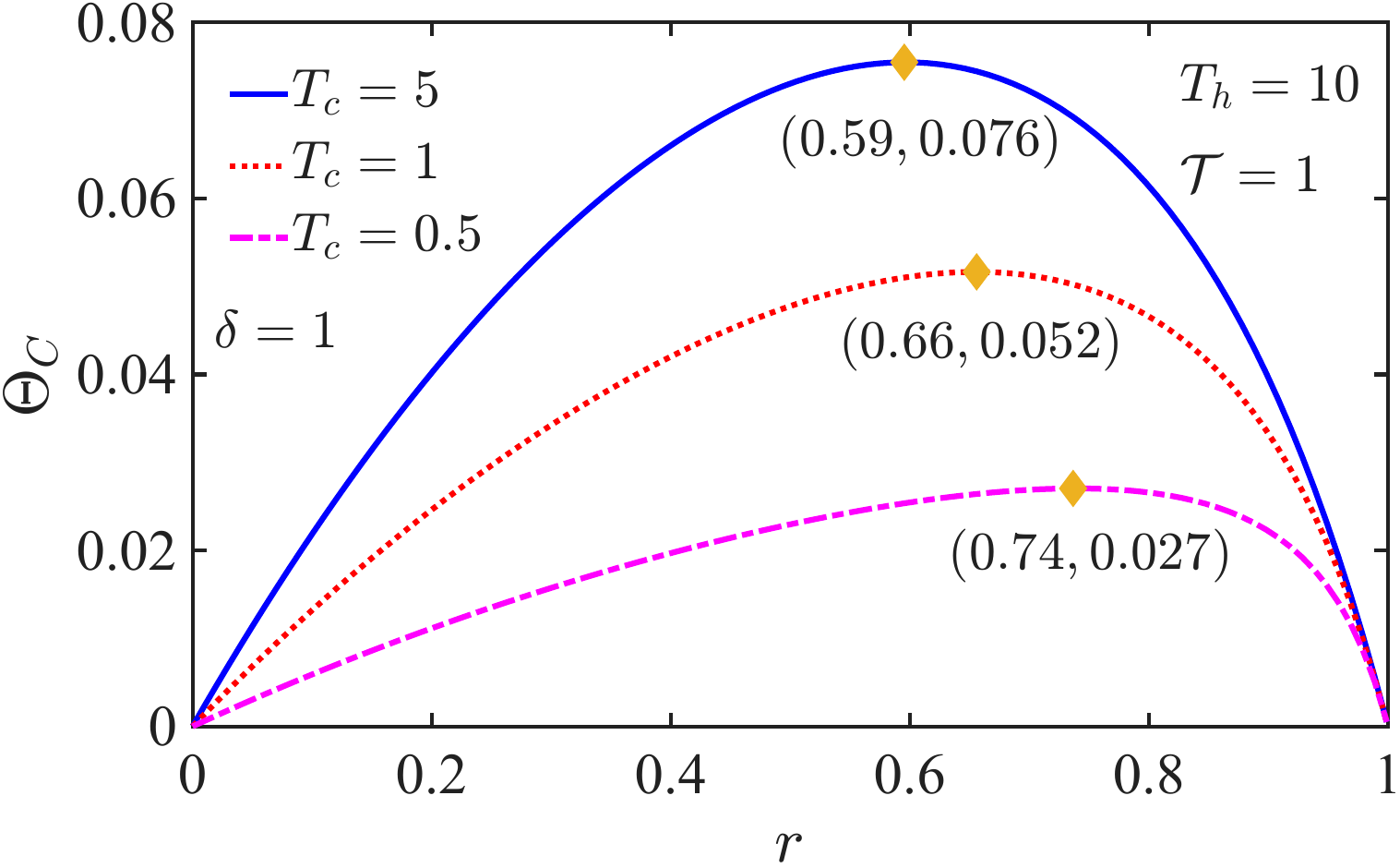}
\label{fig:fig5}}\\
\subfloat[]{
\includegraphics[width=1\columnwidth]{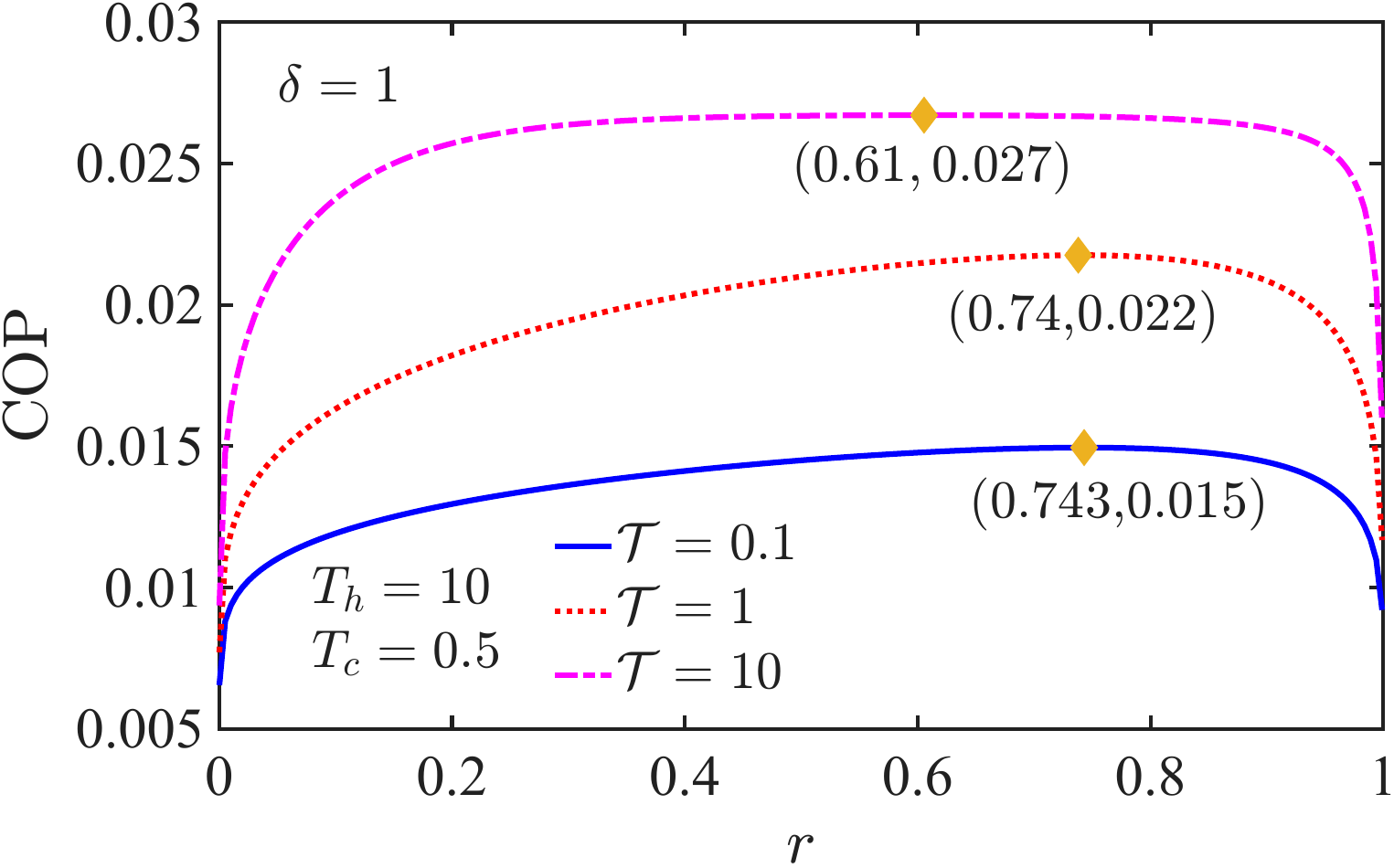}
\label{fig:fig6}}
\caption{\textbf{(a)} Cooling power $\Theta_C$ as a function of the time-allocation parameter $r$ for different cold-reservoir temperatures $T_c$ at fixed $T_h=10$. The calculations are performed under the maximum cooling-per-cycle condition ($\delta=1$) for a fixed total cycle duration $\mathcal T = 1$. \textbf{(b)} Coefficient of performance (COP) as a function of $r$ for different values of $\mathcal{T}$. In both the figures, the yellow diamonds indicate the locations of the numerical maxima of each curve. 
}
\label{fig}
\end{figure}
In the limit $r\rightarrow0$, the duration of the cold-reservoir interaction becomes vanishingly small. The demon-bit system then undergoes very few transitions within the allowed $0d\leftrightarrow1u$ subspace, resulting in negligible heat extraction from the cold reservoir. Consequently, $\Theta_C$ approaches zero.
In the opposite limit $r\rightarrow1$, the hot-reservoir interaction becomes vanishingly short. Although the cold-reservoir contact is then sufficiently long to establish transitions within the allowed subspace, the demon is unable to relax efficiently during the hot-reservoir stage. The hot contact therefore becomes the rate-limiting step of the cycle, again suppressing the net heat current. Between these two limits, both contacts contribute effectively to the cyclic dynamics, producing a maximum $\Theta_C$ at an intermediate value of $r$. 

The maxima in Fig.~(\ref{fig:fig3}), marked by yellow
diamonds, occur at $r^*>1/2$. This follows directly
from Eq.~(\ref{eq:x_optimal}), since
\begin{equation}
    \sqrt{\chi}-x^*=
    \frac{\sqrt{\chi}(1-\sqrt{\chi})
    [2-\sqrt{2(1-\delta\omega)}]}
    {2+\sqrt{2\chi(1-\delta\omega)}}>0
\end{equation}
for $0<\chi<1$ and $0<1-\delta\omega<2$.
Using Eq.~(\ref{eq:exact_optimal_times}), we obtain
$r^*>1/2$.
The origin of this asymmetry lies in the intrinsic
difference between the two thermal contacts, despite
their equal microscopic relaxation times.
During the hot contact, the demon undergoes thermal
transitions independently of the bit, whereas during
the cold contact, transitions are restricted to the
joint configurations $0d$ and $1u$.
This difference is reflected in the dependence of
$G$ on the two contact parameters.

To examine whether this preference for a longer cold
contact extends beyond the optimal allocation, we
consider the antisymmetric part of $G$ under the
exchange of $\xi_h$ and $\xi_c$,
\begin{equation}
    \begin{aligned}
    G_a(\xi_h,\xi_c)
    &\equiv
    \frac{G(\xi_h,\xi_c)-G(\xi_c,\xi_h)}{2}\\
    &=g_a(\xi_h,\xi_c)(\xi_c-\xi_h).
    \end{aligned}
\end{equation}
Using Eq.~(\ref{Eq:G}), we obtain
\begin{equation}
    g_a(\xi_h,\xi_c)
    =
    \frac{(1-\sigma\omega)(1+\delta\omega)\xi_h\xi_c}
    {2\mathcal{D}(\xi_h,\xi_c)
    \mathcal{D}(\xi_c,\xi_h)},
\end{equation}
where
\begin{equation}
    \mathcal{D}(\xi_h,\xi_c)
    =2\xi_h+(1-\delta\omega)\xi_c(1-\xi_h).
\end{equation}
Since $g_a(\xi_h,\xi_c)>0$ for positive contact
durations, we have
$G(\xi_h,\xi_c)>G(\xi_c,\xi_h)$ whenever
$\xi_c>\xi_h$.
For equal relaxation times, $\xi_c>\xi_h$ is
equivalent to $t_c>t_h$, or $r>1/2$.
Furthermore, exchanging the hot and cold contact
durations at fixed cycle duration corresponds
to replacing $r$ by $1-r$ and hence to exchanging
$\xi_h$ and $\xi_c$.
We therefore obtain
\begin{equation}
    G(r)>G(1-r), \qquad \frac{1}{2}<r<1,
\end{equation}
at fixed reservoir temperatures, cycle duration,
and incoming-bit bias.
Since the cooling power is proportional to $G$
with a positive proportionality factor in the
refrigerator regime, this implies
\begin{equation}
    \Theta_C(r)>\Theta_C(1-r),
    \qquad \frac{1}{2}<r<1.
\end{equation}
Thus, for any unequal division of the cycle time
into two positive contact durations, assigning
the longer duration to the cold contact yields
a larger cooling power than assigning it to
the hot contact.
The preference for a longer cold contact is
therefore not restricted to the optimal allocation
but is a general property of the current under
the exchange of contact durations.

Figure~(\ref{fig:fig4}) shows the corresponding variation of $\Delta S_{\mathrm{bit}}$ with the time-allocation parameter $r$ for the same set of cycle durations. As expected, larger cycle times allow more transitions to occur and therefore lead to larger changes in the information entropy. Similar to $\Theta_C$, $\Delta S_{\mathrm{bit}}$ also exhibits a non-monotonic dependence on $r$, reflecting the competition between the hot- and cold-reservoir dynamics.

It can be seen that the entropy increase and the cooling power are
maximized at the same time allocation.
To establish this, write
\begin{equation}
   \Delta S_{\mathrm{bit}}=h(p_1+\Phi)-h(p_1), 
   \label{Eq:deltaSB_new}
\end{equation}
where
$h(p)=-p\ln p-(1-p)\ln(1-p)$.
In the refrigerator regime, $\delta>\epsilon>0$,
the outgoing probability satisfies
\begin{equation}
p'_1
=
\frac{1-[(1-G)\delta+G\epsilon]}{2}
<
\frac12,
\end{equation}
because $0<G<1$.
At fixed incoming-bit bias,
\begin{equation}
\frac{\partial\Delta S_{\mathrm{bit}}}{\partial\Phi}
=
\ln\frac{1-p'_1}{p'_1}>0.
\end{equation}
The single-bit entropy increase is therefore a
strictly increasing function of the heat transfer.
Consequently, at fixed cycle duration, the allocation
that maximizes $\Phi$ also maximizes both
$\Delta S_{\mathrm{bit}}$ and $\Theta_C$.

Another observation is that the optimal allocation of time between the two thermal contacts depends on the reservoir temperatures. Figure~(\ref{fig:fig5}) shows the $\Theta_C$ as a function of $r$ for different cold-reservoir temperatures while keeping $T_h$ fixed. 
As the cold-reservoir temperature decreases, the maximum shifts toward larger values of \(r\). Lower temperatures suppress the excitation \(0d\rightarrow1u\) responsible for extracting heat from the cold reservoir. Under the assumed fixed relaxation times, the resulting change in the transition bias shifts the optimal allocation toward a longer cold-reservoir contact.
% As the cold-reservoir temperature decreases, the maximum shifts toward larger values of $r$. This behavior originates from the reduction of the intrinsic transition rates between the states $0d$ and $1u$ at lower temperatures. To compensate for these slower dynamics, a larger fraction of the available cycle time must be allocated to the cold-reservoir interaction.
\subsubsection{Coefficient of Performance (COP)}
While the cooling power characterizes the rate of refrigeration, it does not quantify the thermodynamic cost associated with achieving that cooling. For this purpose, we introduce the COP, defined as the ratio of the heat extracted from the cold reservoir to the work required for operating the refrigerator. In the present model, work is required
to restore each processed bit to the input distribution
$(p_0,p_1)$ while in contact with the hot reservoir.
For the individual-bit resetting protocol specified
in Sec.~\ref{sec:model}, the minimum average work is
the change in the bit's marginal free energy.
Since the bit states have equal energies, this gives
$W_{\mathrm{reset}}^{\min}=T_h\Delta S_{\mathrm{bit}}$ \cite{Parrondo2015}.
This minimum is approached through an ideal
quasistatic resetting operation that does not exploit
correlations with the demon or other bits.

Using this minimum resetting cost, we define
\begin{equation}
{\rm COP}
=
\frac{\Phi}{T_h\Delta S_{\mathrm{bit}}}.
\label{cop1}
\end{equation}
This expression gives the COP under ideal
individual-bit resetting and provides an upper
bound on the achievable COP for the specified
protocol at fixed operating parameters.
Additional dissipation during resetting increases
the required work and therefore reduces the COP.

Figure~(\ref{fig:fig6}) shows the variation of COP as a function of the time-allocation parameter $r$ for different values of the total cycle time $\mathcal T$ under the maximum cooling-per-cycle condition ($\delta=1$). In contrast to the cooling power, the COP
increases with increasing cycle duration.
This indicates that the information-processing
cost per unit heat extracted from the cold
reservoir decreases as more time is available
for the thermal contacts.

For a fixed cycle time, the COP exhibits a
non-monotonic dependence on $r$, similar to
that observed for the cooling power.
Both quantities attain their maxima at the
same intermediate allocation.
This coincidence follows from the dependence
of the COP on $\Phi$.
Differentiating Eq.~(\ref{cop1}) with respect
to $\Phi$ gives
\begin{equation}
\frac{\partial\,{\rm COP}}{\partial\Phi}
=
\frac{\Delta S_{\mathrm{bit}}-\Phi h'(p_1+\Phi)}
     {T_h(\Delta S_{\mathrm{bit}})^2}.
\label{eq:cop_monotonic_current}
\end{equation}
The strict concavity of $h$ implies
\begin{equation}
h(p_1+\Phi)-h(p_1)
>
\Phi h'(p_1+\Phi)
\end{equation}
for $\Phi>0$, and therefore
$\partial\,{\rm COP}/\partial\Phi>0$.
Consequently, at fixed reservoir temperatures,
incoming-bit bias, and cycle duration, the
allocation that maximizes $\Phi$
also maximizes the COP and cooling power.
Together with the corresponding result for
$\Delta S_{\mathrm{bit}}$, this establishes that all three
quantities attain their maxima at the exact
allocation given by
Eq.~(\ref{eq:exact_optimal_times}).

At the maximum CPC condition, $\delta=1$,
the incoming-bit entropy vanishes and
$p'_1=\Phi$, so that $\Delta S_{\mathrm{bit}}=h(\Phi)$.
Writing $\Phi_m^*\equiv\Phi^*|_{\delta=1}$,
the COP at maximum cooling power is therefore
\begin{equation}
{\rm COP}_{\mathrm{opt}}(\mathcal T)
=
\frac{\Phi_m^*}{T_h h(\Phi_m^*)},
\label{eq:cop_exact_optimum}
\end{equation}
where $\Phi_m^*$ is obtained from
Eq.~(\ref{eq:Phi_optimal_exact}).
The optimal allocation derived above maximizes the
COP at a fixed incoming-bit bias. The choice
$\delta=1$, however, maximizes the cooling power
and need not maximize the COP when the bias is
also varied. To examine this distinction, we define
\begin{equation}
\mathrm{COP}_{r}^{\mathrm{opt}}(\delta)
=
\frac{\Phi^*(\delta)}
{T_h\left[
h\left(\frac{1-\delta}{2}+\Phi^*(\delta)\right)
-h\left(\frac{1-\delta}{2}\right)
\right]},
\label{eq:cop_optimal_bias_dependence}
\end{equation}
where $\Phi^*(\delta)$ is given by
Eq.~(\ref{eq:Phi_optimal_exact}).
Here, the reservoir temperatures and cycle duration
are held fixed, and the time allocation is optimized
separately at each bias.

\begin{figure}
\centering
\includegraphics[width=\columnwidth]{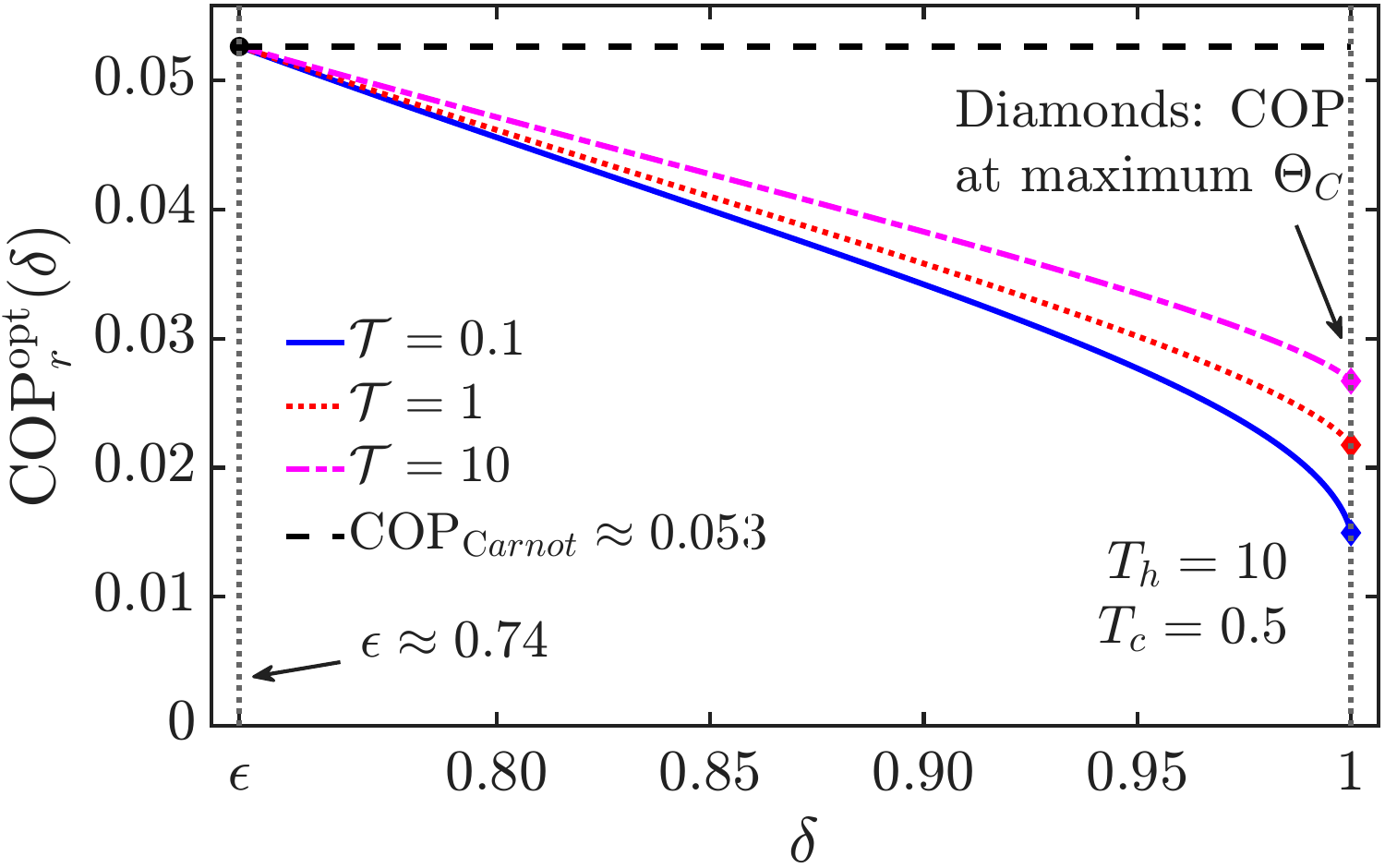}
\caption{
COP optimized over the time-allocation parameter $r$,
$\mathrm{COP}_{r}^{\mathrm{opt}}(\delta)$,
as a function of the incoming-bit bias $\delta$
for different cycle durations $\mathcal T$,
with $T_h=10$ and $T_c=0.5$.
The dashed horizontal line denotes the Carnot COP,
$\mathrm{COP}_{\mathrm Carnot}=T_c/(T_h-T_c)
\simeq0.05263$.
The open circle indicates the reversible limit
$\delta\to\epsilon^+$, where
$\epsilon\simeq0.7398$ and the cooling power vanishes.
The diamonds at $\delta=1$ mark the COP at maximum
cooling power for each cycle duration.
The vertical dotted lines indicate
$\delta=\epsilon$ and $\delta=1$.
}
\label{fig:cop_bias}
\end{figure}

Figure~\ref{fig:cop_bias} shows
$\mathrm{COP}_{r}^{\mathrm{opt}}(\delta)$ throughout
the refrigerator regime for several cycle durations.
For the parameters shown, the optimized COP decreases
with increasing $\delta$. The diamonds at $\delta=1$
therefore represent the COP at maximum cooling power,
whereas higher COP values are obtained at smaller
biases, closer to the reversible boundary
$\delta=\epsilon$.

The limiting COP follows directly from the
single-bit entropy change. As
$\delta\to\epsilon^+$, the current vanishes and
\begin{equation}
\Delta S_{\mathrm{bit}}
=
\Phi\ln\frac{1+\delta}{1-\delta}
+O(\Phi^2).
\label{eq:entropy_near_reversible_bias}
\end{equation}
Using
$\ln[(1+\epsilon)/(1-\epsilon)]=\beta_c-\beta_h$
in the units $\Delta E=1$, we obtain
\begin{equation}
\lim_{\delta\to\epsilon^+}
\mathrm{COP}_{r}^{\mathrm{opt}}(\delta)
=
\frac{1}{T_h(\beta_c-\beta_h)}
=
\frac{T_c}{T_h-T_c}.
\label{eq:cop_reversible_bias_limit}
\end{equation}
Thus, the Carnot COP is approached at the
reversible boundary for any fixed cycle duration,
but the cooling power vanishes in this limit.
Increasing the bias toward $\delta=1$ raises the
maximum cooling power at the cost of a lower COP,
illustrating the distinction between maximum-power
operation and the reversible limit.

\subsubsection{Short-cycle-time limits}

The exact optimal allocation and cooling power
have simple limits as $\mathcal T\to0$.
At $\delta=1$, Eq.~(\ref{eq:exact_optimal_times})
gives
\begin{equation}
r^*
\longrightarrow
r_0
=
\frac{2}{2+\sqrt{2(1-\omega)}}.
\label{eq:r_short_limit}
\end{equation}
The corresponding maximum cooling power approaches
\begin{equation}
\Theta_C^*
\equiv
\lim_{\mathcal T\to0}\Theta_C^{\max}(\mathcal T)
=
\frac{(1+\sigma)(1-\omega)}
     {\left[2+\sqrt{2(1-\omega)}\right]^2}.
\label{eq:power_short_limit}
\end{equation}
The limiting cooling power is indicated by the
dashed horizontal line in Fig.~(\ref{fig:fig3}).

The optimized current satisfies
$\Phi_m^*=\mathcal T\Theta_C^*+O(\mathcal T^2)$.
Using
$h(\Phi_m^*)=\Phi_m^*[1-\ln\Phi_m^*]
+O((\Phi_m^*)^2)$,
Eq.~(\ref{eq:cop_exact_optimum}) yields
\begin{equation}
{\rm COP}^*
\simeq
\frac{\beta_h}{1-\ln\Phi_m^*}.
\label{eq:cop_short_limit}
\end{equation}
At $\delta=1$, the COP at maximum cooling power
therefore tends to zero as $\mathcal T\to0$,
even though the maximum cooling power approaches
a finite limit. This vanishing COP originates from
the nonanalytic behavior of the binary Shannon
entropy near a perfectly ordered bit distribution:
the minimum resetting work per unit heat extracted
increases logarithmically as $\Phi_m^*\to0$.

\subsection{Performance analysis: Eraser mode}\label{se_3_4}

We now focus on the erasure regime, $\delta_a<\delta<\epsilon$, for which the entropy of the information reservoir decreases on average, $\Delta S_{\mathrm{bit}}<0$. In this regime, the device uses heat flow down the temperature gradient to reduce the single-bit entropy. An important performance measure is therefore the rate at which entropy is removed from the information reservoir.

\subsubsection{Erasure power}
In the erasure regime, the processed bit has a lower
marginal entropy than the incoming bit. Restoring
the input distribution through the ideal individual-bit
resetting operation therefore permits work extraction.
Since the bit states have equal energies and resetting
takes place in contact with the hot reservoir, the
maximum average work extracted under this protocol is
$-T_h\Delta S_{\mathrm{bit}}$ per cycle, consistent with
Szilard's argument \cite{Szilard1929}.

As in the refrigerator regime, we are interested in the rate of useful output production, which motivates the definition of erasure power. We therefore define the erasure power as
\begin{equation}
\Theta_E = 
\frac{-T_h\Delta S_{\mathrm{bit}}}{\mathcal T},
\label{eq:erasure_p}
\end{equation}
where
$\mathcal T$
is the total cycle time as defined previously. Since
$\Delta S_{\mathrm{bit}}<0$, the erasure power is positive and quantifies the rate at which useful information is generated. 

For fixed reservoir temperatures and cycle duration,
the erasure power depends on both the incoming-bit
bias $\delta$ and the time-allocation parameter $r$.
Unlike the refrigerator regime, where the maximum
cooling per cycle occurs at $\delta=1$, the maximum
erasure per cycle occurs at an intermediate bias.
Maximizing the erasure power therefore requires
optimization over both $\delta$ and $r$.

The exact solution for the optimal time allocation
simplifies this joint optimization.
We first consider the optimization with respect
to the time allocation at fixed incoming-bit bias
and cycle duration.
Differentiating the erasure power with respect
to the current gives
\begin{equation}
\frac{\partial\Theta_E}{\partial\Phi}
=
-\frac{T_h}{\mathcal T}
\ln\frac{1-p'_1}{p'_1}.
\label{eq:erasure_current_derivative}
\end{equation}
In the erasure regime, $\Phi<0$ implies
$p'_1<p_1$. If $p'_1\geq 1/2$, both
$p'_1$ and $p_1$ would lie on the decreasing
branch of the binary Shannon entropy function,
implying $h(p'_1)>h(p_1)$.
This contradicts the condition for information
erasure, $h(p'_1)<h(p_1)$.
Therefore, $p'_1<1/2$, and the derivative in
Eq.~(\ref{eq:erasure_current_derivative})
is strictly negative.
At fixed incoming-bit bias, once erasure is achieved,
a further decrease in $\Phi$ reduces the outgoing-bit
entropy and increases the erasure power.
Recalling that $\Phi=(\delta-\epsilon)G/2$
and that $\delta<\epsilon$ in the erasure
regime, maximizing $G$ minimizes $\Phi$.
Thus, for any incoming-bit bias that permits
erasure, the time allocation that maximizes
$G$ also maximizes the erasure power and is
given by Eq.~(\ref{eq:exact_optimal_times}).

At this optimal allocation, the erasure power is
\begin{equation}
\Theta_E^{\mathrm{opt}}(\delta;\mathcal T)
=
-\frac{T_h}{\mathcal T}
\left[
h\left(\frac{1-\delta}{2}+\Phi^*\right)
-
h\left(\frac{1-\delta}{2}\right)
\right],
\label{eq:erasure_power_optimal_allocation}
\end{equation}
where $\Phi^*$ is given by
Eq.~(\ref{eq:Phi_optimal_exact}).
The maximum erasure power
$\Theta_E^{\max}(\mathcal T)$ is then obtained by
numerically maximizing this expression over
$\delta$ in the erasure regime.
The exact solution for the optimal allocation
thus reduces the joint optimization over
$\delta$ and $r$ to a one-dimensional numerical
optimization over the incoming-bit bias.

\begin{figure}
    %\centering
    \subfloat[]{\includegraphics[width=1\columnwidth]{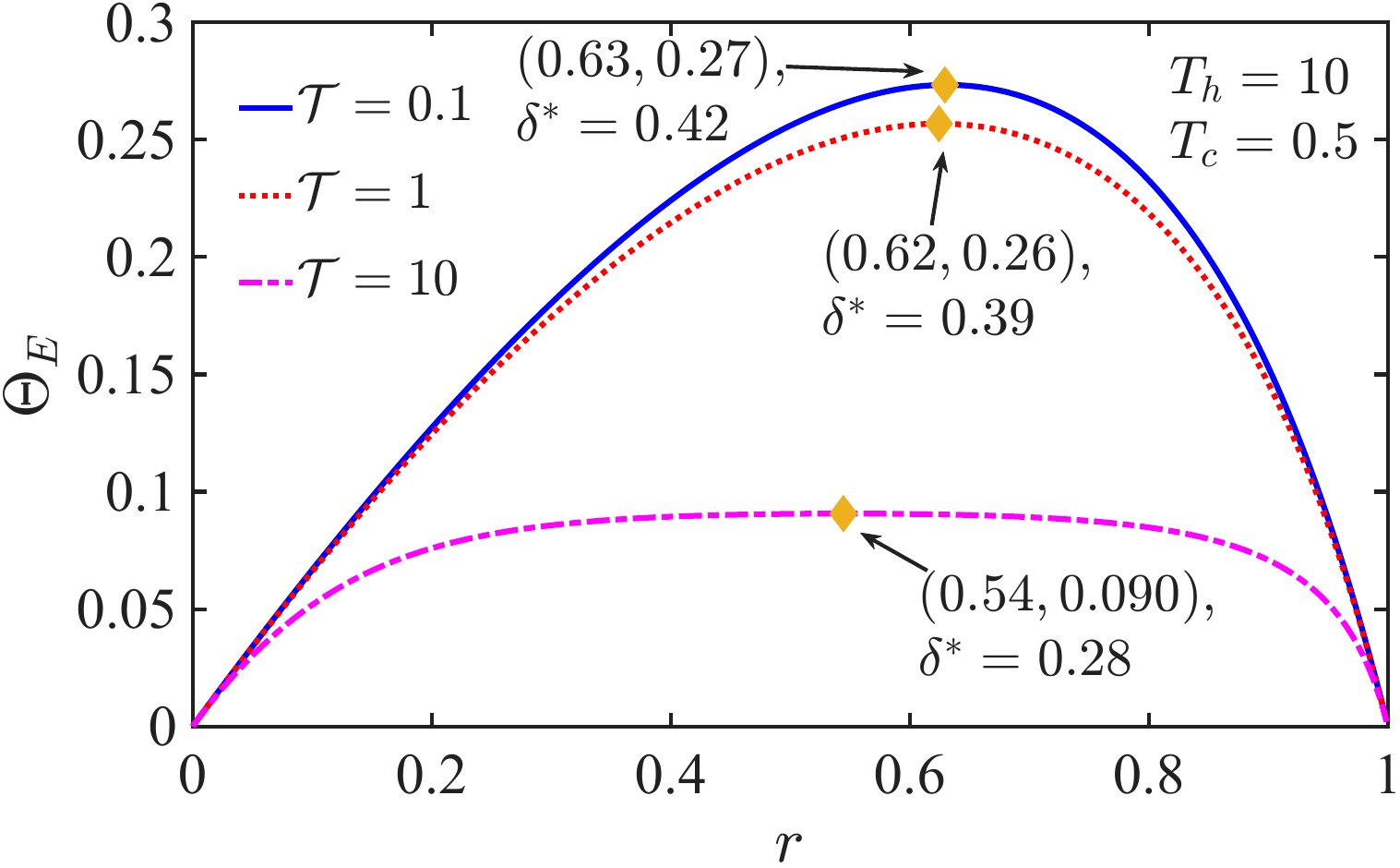}\label{fig:fig7}}\\
    \subfloat[]{\includegraphics[width=1\columnwidth]{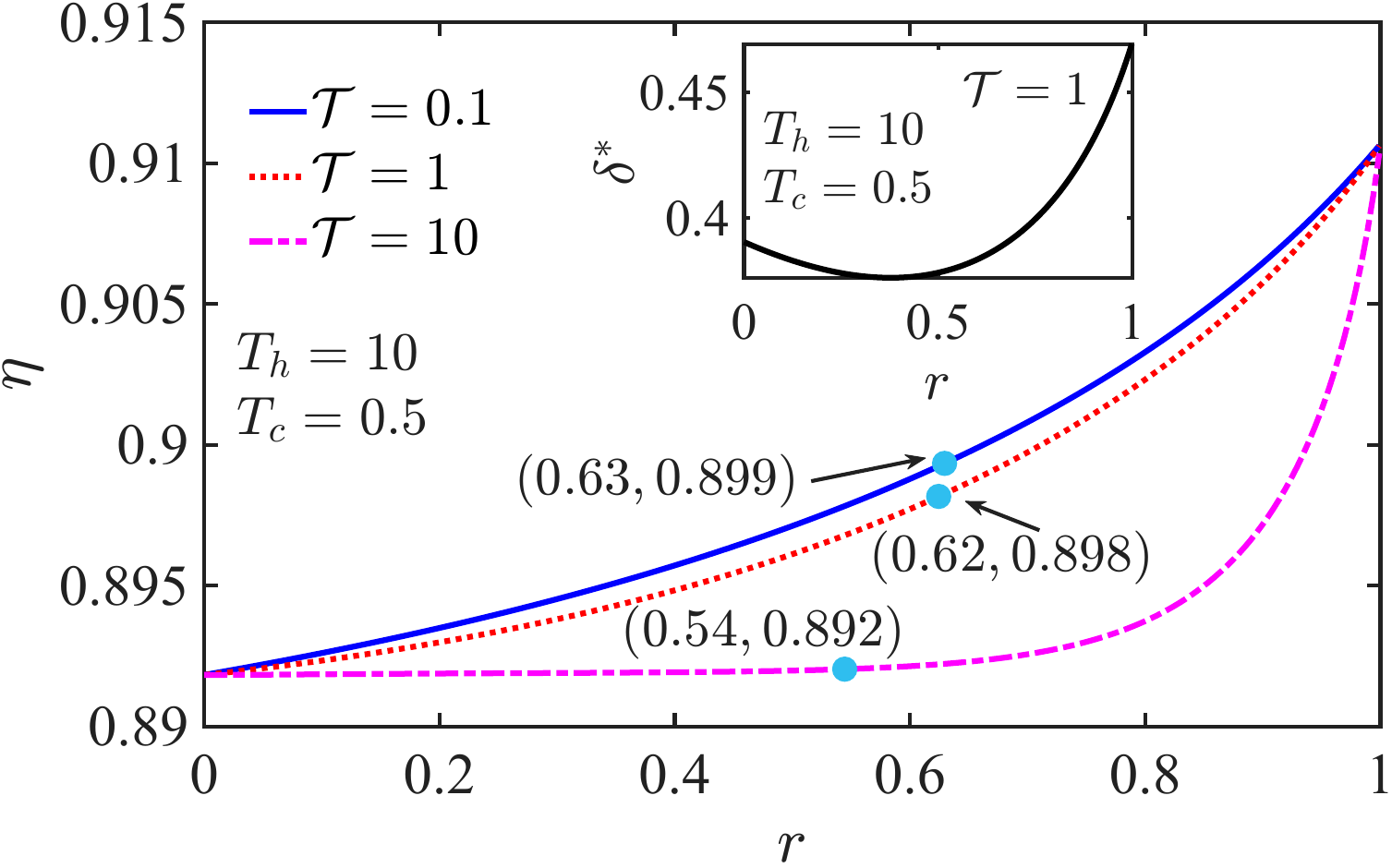}\label{fig:fig8}}
    \caption{\textbf{(a)} Erasure power $\Theta_E$ as a function of 
the time-allocation parameter $r$ with the incoming-bit bias optimized at each $r$, for different values of total cycle time 
$\mathcal{T}$. The yellow diamonds mark the maxima. \textbf{(b)}  Efficiency $\eta$ at the same optimized bias as a function of 
$r$ for the same values of $\mathcal{T}$. The inset shows the dependence of $\delta^*$ (the bias minimizing $\Delta S_{\mathrm{bit}}$) on $r$ for the given parameters represented in the inset. Blue circles mark the efficiency at maximum erasure power, corresponding to the yellow diamonds in (a). Both $\Theta_E$ and $\eta$ increase with decreasing $\mathcal{T}$ for a fixed $r$.}
    \label{fig:erasure_power_efficiency}
\end{figure}

To illustrate how the performance varies with
the time allocation, we also optimize the
incoming-bit bias separately at each fixed $r$.
We denote this bias by $\delta^*(r)$; it minimizes
$\Delta S_{\mathrm{bit}}$ and therefore maximizes the work
output per cycle at that allocation. The dependence
of $\delta^*$ on $r$, illustrated in the inset
of Fig.~(\ref{fig:fig8}), reflects how the relative
durations of the two thermal contacts affect the
input statistics that maximize the entropy reduction.

Figure~(\ref{fig:fig7}) shows the resulting erasure
power as a function of $r$ for different cycle
durations, with the bias set to $\delta^*(r)$
at each point. The maximum of each curve
corresponds to the joint optimum obtained from
Eq.~(\ref{eq:erasure_power_optimal_allocation}).
As $r\to0$ or $r\to1$, one of the two contacts
vanishes, and Eq.~(\ref{Eq:G}) gives $\Phi\to0$.
The single-bit entropy reduction and hence the erasure
power also vanish. Between these limits, the erasure
power attains a maximum at an intermediate allocation.
The value $\delta^*_m$ marked on each curve is the 
optimal bias $\delta^*$ evaluated at the corresponding 
$r^*$. It can also be seen that the entire $\Theta_E$ curve shifts upward and the maximum value increases, as $\mathcal{T}$ decreases.

\subsubsection{Efficiency}
In the erasure regime, the device absorbs
an amount of heat $-\Phi$ from the hot
reservoir during the thermal-contact dynamics
and delivers it to the cold reservoir.
During the subsequent ideal individual-bit
resetting operation, an additional amount
of heat $-T_h\Delta S_{\mathrm{bit}}$ is absorbed from
the hot reservoir and converted into work.
The total heat absorbed from the hot
reservoir over the complete cycle is therefore
$-\Phi-T_h\Delta S_{\mathrm{bit}}$, while the useful
work output is $-T_h\Delta S_{\mathrm{bit}}$.
The efficiency is consequently defined as
\begin{equation}
\eta =  \frac{-T_h \Delta S_{\mathrm{bit}}}{-\Phi - T_h \Delta S_{\mathrm{bit}}} \;,
\label{eta}
\end{equation}
where the numerator on the right is the work extracted and the denominator is the net heat absorbed from 
the hot reservoir. $\Phi$ and $\Delta S_{\mathrm{bit}}$ are negative quantities when $\delta_a < \delta < \epsilon$. 

Figure~(\ref{fig:fig8}) shows the variation of the efficiency $\eta$ as functions of the allocation 
parameter $r$ for different values of the total cycle time 
$\mathcal{T}$. The efficiency $\eta$ behaves qualitatively differently from 
the erasure power. While $\Theta_E$ vanishes at both 
$r \to 0$ and $r \to 1$ because the absolute entropy 
reduction per cycle goes to zero, the efficiency remains 
finite at both limits. This is because both the numerator 
$T_h(-\Delta S_{\mathrm{bit}})$ and denominator $-\Phi - T_h\Delta S_{\mathrm{bit}}$ 
of Eq.~(\ref{eta}) vanish at the same rate as one reservoir 
contact is suppressed, leaving their ratio finite.

For the parameters shown, the efficiency increases
monotonically with $r$ along the bias-optimized
operating conditions $\delta^*(r)$. This implies a
decrease in the ratio $(-\Phi)/(-T_h\Delta S_{\mathrm{bit}})$,
i.e., the heat delivered to the cold reservoir per unit
useful work output, even though the absolute work output
vanishes as $r\to1$.

For the parameters studied, decreasing the
cycle duration at fixed time allocation
increases both the erasure power and the
efficiency when the incoming-bit bias is
optimized for erasure power.
The erasure regime therefore exhibits operating
conditions under which a reduction in cycle
duration improves both performance measures,
in contrast to the power--COP trade-off found
in the refrigerator regime at $\delta=1$.

The blue circles in Fig.~(\ref{fig:fig8}) indicate
the efficiencies at maximum erasure power,
evaluated at the allocations marked by yellow
diamonds in Fig.~(\ref{fig:fig7}).
For example, at $\mathcal T=0.1$, the efficiency
at maximum erasure power is $\eta\approx89.9\%$,
approximately $99\%$ of the largest efficiency
along the corresponding curve.

As the reversible boundary is approached
from the erasure side, $\delta\to\epsilon^-$,
the current vanishes and the single-bit
entropy change satisfies
\begin{equation}
\Delta S_{\mathrm{bit}}\simeq
\Phi\ln\frac{1+\epsilon}{1-\epsilon}
=\Phi(\beta_c-\beta_h).
\end{equation}
Substituting this expression into Eq.~(\ref{eta})
gives
\begin{equation}
\lim_{\delta\to\epsilon^-}\eta
=1-\frac{T_c}{T_h}
=\eta_C.
\end{equation}
Thus, the Carnot efficiency is approached
at the reversible boundary, where both
the erasure power and the heat input
per cycle vanish.

\subsubsection{High-temperature limit and the emergence
of the low-dissipation EMP bound}

A notable feature of the erasure regime is that the
efficiency at maximum erasure power approaches the
upper efficiency-at-maximum-power (EMP) bound of low-dissipation heat engines in
the high-temperature limit. For $T_h,T_c\gg1$, the
demon's energy gap is small compared with the thermal
energies of both reservoirs, and the thermal
parameters satisfy
$\sigma\simeq\beta_h/2$ and
$\omega\simeq\beta_c/2$.
The optimal incoming-bit bias also approaches zero,
so that both the incoming and outgoing bit
distributions become nearly unbiased.
This permits an analytical expansion of the
single-bit entropy and an explicit determination
of the efficiency at maximum erasure power.

The limiting behavior can be understood from
Eq.~(\ref{eta}), written as
\begin{equation}
\eta
=
\frac{1}
{1+\Phi/(T_h\Delta S_{\mathrm{bit}})}.
\end{equation}
In the erasure regime, the ratio
$\Phi/(T_h\Delta S_{\mathrm{bit}})$ compares the heat delivered
to the cold reservoir, $-\Phi$, with the useful
work output, $-T_h\Delta S_{\mathrm{bit}}$.
A smaller value of this ratio corresponds to a
larger fraction of the heat absorbed from the hot
reservoir being converted into work.
Using the exact optimal heat transfer and optimizing
the leading-order erasure power over the input
bias, we obtain
\begin{equation}
\frac{\Phi_{\mathrm{opt}}}
     {T_h\Delta S_{\mathrm{bit},\mathrm{opt}}}
\simeq
\frac{\beta_h}{\epsilon},
\qquad
\epsilon\simeq\frac{\beta_c-\beta_h}{2}.
\end{equation}
Here the subscript ``opt'' denotes optimization
over both the time allocation and the incoming-bit
bias.
The dependence on the cycle duration cancels
from this ratio at leading order. Consequently,
as both reservoir temperatures increase at fixed
$T_h/T_c$,
\begin{equation}
\eta^*
\longrightarrow
\frac{\beta_c-\beta_h}{\beta_c+\beta_h}
=
\frac{\eta_C}{2-\eta_C},
\label{eq:high_temperature_emp}
\end{equation}
where $\eta_C=1-T_c/T_h$ is the Carnot efficiency.
The detailed derivation is presented in
Appendix~\ref{app:high_temperature_emp}. The limiting expression coincides with the upper
EMP bound derived by Esposito \emph{et al.} for
low-dissipation heat engines
\cite{PhysRevLett.105.150603}.
The agreement thus establishes a connection between the optimized performance of this information engine and that of low-dissipation heat engines.

\begin{figure}
\includegraphics[width=1\columnwidth]{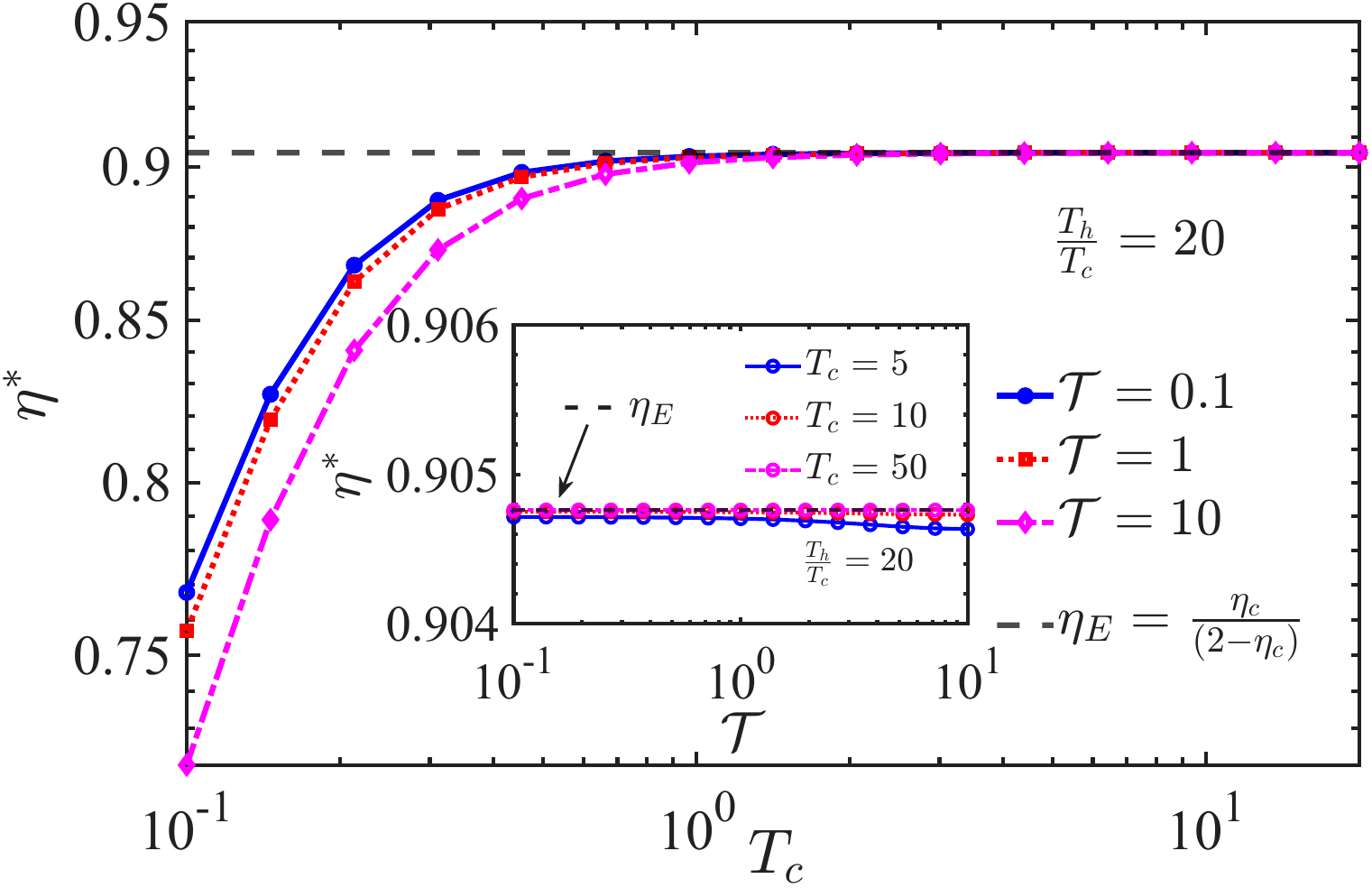}
\caption{\label{fig:fig9}
Efficiency at maximum erasure power, $\eta^*$, as a function of the cold-reservoir temperature $T_c$ for different total cycle times $\mathcal{T}$. The dashed horizontal line denotes the upper EMP bound for low-dissipation heat engines.
As both reservoir temperatures are increased while keeping the ratio $T_h/T_c=20$ fixed, the EMP approaches this bound from below. The inset shows $\eta^*$ as a function of $\mathcal{T}$ for several values of $T_c$, illustrating the same convergence behavior. The Carnot efficiency $\eta_C=1-T_c/T_h$ is identical for all curves. The horizontal axes are logarithmic.
}
\end{figure}

Figure~(\ref{fig:fig9}) illustrates this convergence
for several cycle durations. 
For the parameters
shown, the EMP approaches the limiting value
from below as the reservoir temperatures increase.
Although the optimal bias and maximum erasure
power depend on $\mathcal T$, the limiting
efficiency does not.

\subsubsection{Short-cycle-time behavior of the
maximum erasure power}

We now examine the short-cycle-time limit of the
maximum erasure power at fixed reservoir temperatures.
Expanding the exact optimal current in
Eq.~(\ref{eq:Phi_optimal_exact}) for $\mathcal T\to0$,
we obtain
\begin{equation}
\Phi^*=\mathcal T L(\delta)+O(\mathcal T^2),
\label{eq:erasure_short_current_expansion}
\end{equation}
where
\begin{equation}
L(\delta)=
\frac{(\delta-\epsilon)(1-\sigma\omega)}
     {\left[2+\sqrt{2(1-\delta\omega)}\right]^2}.
\label{eq:erasure_short_current_coefficient}
\end{equation}
For $-1<\delta<1$, expansion of the single-bit
entropy about the incoming probability gives
\begin{equation}
\Delta S_{\mathrm{bit}}
=\Phi^*\ln\frac{1+\delta}{1-\delta}
+O((\Phi^*)^2).
\end{equation}
Consequently, the entropy change per cycle is
$O(\mathcal T)$, and
Eq.~(\ref{eq:erasure_power_optimal_allocation}) gives
\begin{equation}
\begin{split}
\Theta_{E,0}(\delta)
&\equiv\lim_{\mathcal T\to0}
\Theta_E^{\mathrm{opt}}(\delta;\mathcal T)\\
&=\frac{T_h(\epsilon-\delta)(1-\sigma\omega)}
{\left[2+\sqrt{2(1-\delta\omega)}\right]^2}
\ln\frac{1+\delta}{1-\delta}.
\end{split}
\label{eq:erasure_short_power_bias}
\end{equation}

\begin{figure}[]
\includegraphics[width=1\columnwidth]{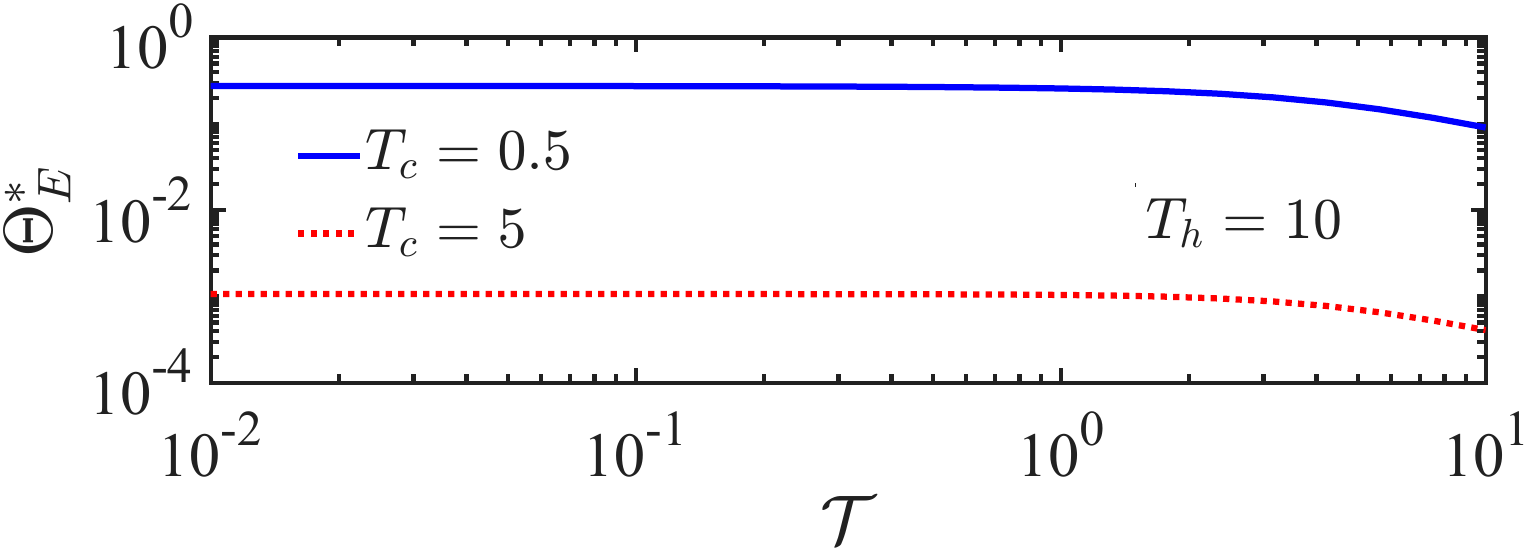}
\caption{\label{fig:fig10}
Maximum erasure power $\Theta_E^*$ as a function
of the total cycle time $\mathcal T$ for different
cold-reservoir temperatures $T_c$.
At fixed reservoir temperatures, the maximum
erasure power approaches a finite,
temperature-dependent value as $\mathcal T\to0$.
Both axes are logarithmic.}
\end{figure}

To establish the limit after optimization over
$\delta$, we note that the erasure condition
in Eq.~(\ref{eq:erasure_bias_bound}), together with
$G\leq1/2$, confines all biases permitting erasure
to the interval $[-\epsilon/3,\epsilon]$.
The maximum may be taken over this fixed interval
using Eq.~(\ref{eq:erasure_power_optimal_allocation}),
since biases outside the erasure regime yield
non-positive erasure power, while $\delta=\epsilon/2$
permits erasure for any positive cycle duration.
At fixed positive reservoir temperatures,
$0<\epsilon<1$, so the incoming probabilities
remain bounded away from zero and unity on this
interval. The expansion of $\Phi^*$ is uniform
there, since its denominator remains strictly
positive. The entropy expansion is therefore
also uniform for sufficiently small $\mathcal T$,
and $\Theta_E^{\mathrm{opt}}(\delta;\mathcal T)
=\Theta_{E,0}(\delta)+O(\mathcal T)$ uniformly
on the interval. Thus, the short-cycle-time limit
and the maximization over the bias can be
interchanged.
Since $\Theta_{E,0}(\delta)$ is non-positive
for $-\epsilon/3\leq\delta\leq0$, vanishes at
$\delta=\epsilon$, and is positive for
$0<\delta<\epsilon$, we obtain
\begin{equation}
\lim_{\mathcal T\to0}\Theta_E^{\max}(\mathcal T)
=\max_{0\leq\delta\leq\epsilon}\Theta_{E,0}(\delta).
\label{eq:erasure_short_max_power}
\end{equation}
The right-hand side is finite and strictly
positive, establishing analytically the
short-cycle-time saturation of the maximum
erasure power. Only the maximization of
Eq.~(\ref{eq:erasure_short_power_bias}) over $\delta$
needs to be performed numerically. Figure~(\ref{fig:fig10})
illustrates this saturation for several reservoir
temperatures.

\section{Summary and Discussion}\label{sec3}

We have investigated a finite-time autonomous Maxwell refrigerator in which a two-state demon interacts sequentially with hot and cold thermal reservoirs while processing a continuous stream of bits. The model extends the equilibrium MR model studied
in Ref.~\cite{PhysRevE.103.022131} by introducing
finite interaction durations with both reservoirs,
thereby enabling a systematic study of how the
thermal-contact durations affect power, efficiency,
and the single-bit entropy change. It also differs fundamentally from the original MR \cite{Mandal2013a}, in which the demon--bit system is simultaneously coupled to both thermal reservoirs. The sequential-contact architecture considered here retains analytical tractability while capturing the interplay between finite-time relaxation and information processing that governs the performance of microscopic information engines.

As in the previous MR models, the device exhibits
refrigerator and erasure regimes, together with
a region in which neither function is performed. In the refrigerator regime, information stored in the incoming stream of bits is consumed to drive heat transfer from the cold reservoir to the hot reservoir. In the erasure regime, thermal resources are used
to generate a lower-entropy outgoing bit
distribution, whose increased capacity for work
extraction can be used during the subsequent
individual-bit resetting step. While finite interaction times do not alter the qualitative operating regimes of the device, they give rise to nontrivial optimization problems involving power, efficiency, and the allocation of cycle time between the hot and cold thermal contacts.

The thermodynamic interpretation of the performance
measures depends on how the processed bits are
restored to their input distribution.
We consider individual-bit resetting in contact
with the hot reservoir, without exploiting
correlations with the demon or other bits.
For this protocol, the ideal resetting work is
determined by the single-bit entropy change,
$W_{\mathrm{reset}}^{\min}=T_h\Delta S_{\mathrm{bit}}$.
This gives the COP and erasure power a direct
operational meaning without requiring the
outgoing bit values to be statistically
independent. The resulting performance measures
use the minimum resetting work and neglect the
resetting duration; finite-time losses associated
with an explicit resetting implementation are
therefore not included.

The finite-time formulation makes it possible
to determine how a fixed cycle time should be
distributed between the two thermal contacts.
For equal relaxation times, we obtain exact
expressions for the optimal allocation and
the corresponding net bit current at arbitrary cycle
durations. At fixed incoming-bit bias, the
optimal allocation is independent of the
hot-reservoir temperature, although it depends
on the cold-reservoir temperature and the
available cycle time. In the refrigerator
regime, the cooling power, COP, and single-bit
Shannon entropy increase attain their maxima
at exactly the same allocation.
This coincidence follows analytically from
the monotonic dependence of both the COP
and $\Delta S_{\mathrm{bit}}$ on the cooling current
at fixed incoming-bit bias and cycle duration.

A contrasting behavior emerges when the total
cycle duration itself is varied while maintaining
the optimal allocation at each cycle duration.
The cooling power decreases monotonically with cycle
duration at any fixed allocation and refrigerator bias.
At the maximum CPC condition $\delta=1$,
the maximum cooling power increases monotonically
as the cycle duration decreases, whereas the
corresponding COP decreases.
In the short-cycle-time limit, the maximum cooling
power approaches a finite value, while the COP tends
to zero.
The limiting cooling power thus establishes
an upper bound on the refrigeration rate within
the specified operational protocol.
These results demonstrate that the relation
between cooling power and COP depends on
whether one varies the allocation of a fixed
cycle time or the total cycle duration.

The erasure regime reveals a complementary
aspect of the same device.
Here, the reduction in information entropy
produces a resource that can be converted
into work during individual-bit resetting.
The associated erasure power depends on
both the input bias and the allocation of
the cycle time.
For each bias that permits erasure, the
allocation maximizing the magnitude of
the current also maximizes the erasure
power. The exact allocation therefore
reduces the joint optimization to a
numerical optimization over the incoming-bit
bias alone.
For the parameters studied, both the erasure power
and the efficiency increase as the cycle duration
decreases at fixed time allocation, with the input
bias optimized for erasure power. This contrasts
with the refrigerator regime at $\delta=1$, where
shorter cycles increase the maximum cooling power
but reduce the corresponding COP.
At fixed reservoir temperatures, we establish
analytically that the maximum erasure power
approaches a finite, strictly positive value
in the short-cycle-time limit, displaying a
saturation analogous to that of the maximum
cooling power. Its limiting value is obtained
by maximizing Eq.~(\ref{eq:erasure_short_power_bias})
over the incoming-bit bias.

A particularly notable result is the
high-temperature behavior of the efficiency
at maximum erasure power.
Using the exact optimal current and a
systematic expansion of the bit entropy,
we show that, in the high-temperature limit
$\Delta E/T_h,\Delta E/T_c\to0$ at fixed
reservoir-temperature ratio,
$\eta^*\to\eta_C/(2-\eta_C)$.
This limiting efficiency is independent of
the cycle duration $\mathcal T$, although
the optimal incoming-bit bias and maximum
erasure power retain their cycle-duration
dependence.
In this limit, the maximum erasure power
tends to zero, while the ratio of work output
to heat input remains finite.

The limiting expression coincides with
the upper EMP bound derived by Esposito
\emph{et al.} for low-dissipation heat
engines \cite{PhysRevLett.105.150603}.
This agreement suggests a connection between
finite-time optimization in conventional
thermal engines and autonomous information
engines. It does not, by itself, establish
a universal bound for information engines
or a low-dissipation description of the
present model.

It is worth noting that the performance measures remain consistent with
the reversible thermodynamic limits.
As $\delta\to\epsilon$ from the refrigerator
side, the COP approaches the Carnot value
$T_c/(T_h-T_c)$. Thus, the choice $\delta=1$ that maximizes cooling
power does not maximize the COP when the incoming-bit
bias is also varied.
Approaching the same point from the erasure
side, the efficiency tends to
$\eta_C=1-T_c/T_h$.
In both cases, the current and entropy
production vanish.
Away from this reversible limit, the entropy
balance ensures that the COP and efficiency
do not exceed their respective Carnot bounds.

Finally, the sequential-contact framework developed here opens several directions for future investigation. In particular, it would also be useful to examine how
collective processing of the outgoing
bits could exploit temporal correlations
to modify the resetting cost and the
resulting performance.
A quantum extension would allow the
additional roles of coherence and
quantum correlations to be investigated,
including their influence on the
high-temperature EMP limit. More broadly, recent studies have shown that the performance of autonomous MR can be enhanced through nonequilibrium control strategies such as stochastic resetting \cite{PhysRevResearch.5.043066}. Together, these developments suggest that autonomous information engines may provide a useful testing ground for uncovering general principles of nonequilibrium thermodynamic optimization in systems where information itself participates as a thermodynamic resource.

\acknowledgments
This research was supported by an appointment to the JRG Program at the APCTP through the Science and Technology Promotion Fund and Lottery Fund of the Korean Government (K.V. and J.-M.P.). This was also supported by the Korean Local Governments - Gyeongsangbuk-do Province and Pohang City (K.V. and J.-M.P.). This research was supported by Brain Pool program funded by the Ministry of Science and ICT through the National Research Foundation of Korea (RS-2025-25439384) (K.V. and J.-M.P.).

\appendix
\onecolumngrid
\section{Discussion on $\tilde{P_{\mathrm c}}(u;t_2|X,b;t_1)$ and solving the self-consistent equation for $p_c^{\mathrm{ss}}(u)$}\label{appendixA}
When the demon interacts with the hot reservoir for a finite time, it relaxes toward its hot-reservoir equilibrium. If the demon enters the hot reservoir with a probability \( p_c^{\mathrm{ss}}(u) \) (from the previous cold-reservoir stage), then the demon state after a finite time interaction with the hot reservoir is characterized by the steady state probability:
\begin{equation}
p_h^{\mathrm{ss}}(u)= p_h^{\mathrm{eq}}(u) + \Bigl[p_c^{\mathrm{ss}}(u)-p_h^{\mathrm{eq}}(u)\Bigr]\,e^{-t_h/\tau_h}.\label{eq:A1}
\end{equation}
When $t_h \rightarrow \infty$, $p_h^{\mathrm{ss}}(u) \rightarrow p_h^{\mathrm{eq}}(u)$ and when $t_h \rightarrow 0$, $p_h^{\mathrm{ss}}(u) \rightarrow p_c^{\mathrm{ss}}(u)$, where \( p_h^{\mathrm{eq}}(u) \) is the equilibrium probability of being in state \( u \) when interacting with the hot reservoir.

By probability conservation,
\begin{equation} p_h^{\mathrm{ss}}(d)= 1-p_h^{\mathrm{ss}}(u)
\label{eq:Phsd},
\end{equation}

By tracking the demon--bit interaction with the cold reservoir, we consider the following possibilities which contribute to the values of the propagator $\tilde{P_{\mathrm c}}(u;t_c|X,b;0)$ in the Eq.~(\ref{eq:Pc}) of the main text:
\begin{enumerate}[label=(\roman*)]
      \item \textbf{Bit 0, Demon Already $u$:} The incoming bit-demon configuration is $(0, u)$ and no cold-reservoir transition is needed.  
$\text{Contribution:} \quad p_0 \, p_h^{\mathrm{ss}} (u)$
    \item \textbf{Bit 0, demon in \(d\) that flips to \(u\):} The incoming bit-demon configuration is $(0, d)$ and under the cold-reservoir interaction, is found in state $(1, u)$ with probability $p_c^{\mathrm{eq}} (u) \left( 1 - e^{-t_c / \tau_c} \right)$
\[
\text{Contribution:} \quad p_0 \, p_h^{\mathrm{ss}} (d) \, p_c^{\mathrm{eq}} (u) \left( 1 - e^{-t_c / \tau_c} \right)
\]

\item \textbf{Initial bit 1 and demon in \(u\):}
The incoming bit-demon configuration is $(1, u)$ and the probability of finding the system in $(0,d)$ at the end of the cold contact is $p_c^{\mathrm{eq}} (d) \left( 1 - e^{-t_c / \tau_c} \right)$. 
The probability that the combined system
is found in its initial state $(1,u)$ at the
end of the cold-reservoir interaction is $1 - p_c^{\mathrm{eq}} (d) \left( 1 - e^{-t_c / \tau_c} \right)$
\[
\text{Contribution:} \quad p_1 \, p_h^{\mathrm{ss}} (u) \left[ 1 - p_c^{\mathrm{eq}} (d) \left( 1 - e^{-t_c / \tau_c} \right) \right]
\]

\item \textbf{Bit 1, demon in \(d\) (no flip):}
The incoming bit-demon configuration is $(1, d)$. Since the allowed cold-reservoir transitions only operate on the pair $(0, d) \leftrightarrow (1, u)$, this configuration does not evolve—the demon stays in $d$ and the bit remains 1.  

\textbf{Contribution:} This case does not contribute to $p_c^{\mathrm{ss}} (u)$ because the demon remains in the down state.  
\end{enumerate}

Summing all the contributions, 

\begin{equation}
p_c^{\mathrm{ss}} (u) =
p_0 \, p_h^{\mathrm{ss}} (u)
+ p_0 \, p_h^{\mathrm{ss}} (d) \, p_c^{\mathrm{eq}} (u) \left( 1 - e^{-t_c / \tau_c} \right)
+ p_1 \, p_h^{\mathrm{ss}} (u) \Bigl[ 1 - p_c^{\mathrm{eq}} (d) \left( 1 - e^{-t_c / \tau_c} \right) \Bigr]\label{eq:appen_pcss}
\end{equation}
Here $p_h^{\mathrm{ss}} (u)$ and $p_h^{\mathrm{ss}} (d)$ depend on $p_c^{\mathrm{ss}} (u)$. So substitute the expressions of $P_h^{\mathrm{ss}}$ from Eq.~(\ref{eq:A1}) in Eq.~(\ref{eq:appen_pcss}) and solve it for $p_c^{\mathrm{ss}} (u)$.

In our analysis we use the following notations for simplicity:

\begin{itemize}[label={--}]
  \item \( p_0, \, p_1 \): Probabilities for the incoming bit to be 0 or 1.
  \item \( p_h^{\mathrm{eq}}(u) \equiv \pi_h \) and \( p_h^{\mathrm{eq}}(d) = (1-\pi_h) = 1-\pi_h \): The hot-reservoir equilibrium probabilities of the demon.
  \item \( P_c^{\mathrm{eq}}(u) \equiv \pi_c \) and \( P_c^{\mathrm{eq}}(d) = (1-\pi_c) = 1-\pi_c \): The cold-reservoir equilibrium probabilities.
  \item We define
    \[
    1 - \xi_h = e^{-t_h/\tau_h}, \quad \xi_c = 1-e^{-t_c/\tau_c}.
    \]
  \item \( X \equiv p_c^{\mathrm{ss}}(u) \): The demon’s steady-state probability to be in the up state after the cold reservoir.
\end{itemize}

Using $X=p_c^{\mathrm{ss}}(u)$, Eq.~\eqref{eq:A1} gives
\[
p_h^{\mathrm{ss}}(u)=\pi_h\xi_h+(1-\xi_h)X,
\qquad
p_h^{\mathrm{ss}}(d)=1-\pi_h\xi_h-(1-\xi_h)X.
\]
The three contributions to Eq.~\eqref{eq:appen_pcss} are therefore
\begin{align*}
T_1
&=p_0\bigl[\pi_h\xi_h+(1-\xi_h)X\bigr],\\
T_2
&=p_0\pi_c\xi_c
  \bigl[1-\pi_h\xi_h-(1-\xi_h)X\bigr],\\
T_3
&=p_1\bigl[1-(1-\pi_c)\xi_c\bigr]
  \bigl[\pi_h\xi_h+(1-\xi_h)X\bigr].
\end{align*}
Substituting these expressions into $X=T_1+T_2+T_3$ and
collecting the terms proportional to $X$ gives
\begin{align*}
X\Bigl\{
1-(1-\xi_h)
\bigl[p_0-p_0\pi_c\xi_c+p_1(1-\xi_c+\pi_c\xi_c)\bigr]
\Bigr\}
&=
\pi_h\xi_h\bigl[p_0+p_1(1-\xi_c+\pi_c\xi_c)\bigr]\\
&\quad
+p_0\pi_c\xi_c(1-\pi_h\xi_h).
\end{align*}
Using $1-\pi_h\xi_h=(1-\pi_h)+(1-\xi_h)\pi_h$, we obtain
\begin{equation}
X=
\frac{
  \pi_h\xi_h\bigl[p_0+p_1(1-\xi_c+\pi_c\xi_c)\bigr]
  +p_0\pi_c\xi_c\bigl[(1-\pi_h)+(1-\xi_h)\pi_h\bigr]
}{
  1-(1-\xi_h)
  \bigl[p_0-p_0\pi_c\xi_c+p_1(1-\xi_c+\pi_c\xi_c)\bigr]
}.
\label{eq:appendix_X}
\end{equation}
This gives the steady-state up-state probability
$X=p_c^{\mathrm{ss}}(u)$ at the end of the cold contact.

\section{Derivation of \texorpdfstring{$\Phi$}{Phi}}
\label{appendixB}

The net change in the probability of bit value $1$ during one cycle is
\begin{equation}
    \Phi=p_1'-p_1.
\end{equation}
The incoming-bit bias is defined by
\begin{equation}
    \delta=p_0-p_1, \qquad p_0+p_1=1,
\end{equation}
so that
\begin{equation}
    p_0=\frac{1+\delta}{2}, \qquad
    p_1=\frac{1-\delta}{2}.
\end{equation}

We write the steady-state probability in Eq.~\eqref{eq:appendix_X} as
\begin{equation}
    X=\frac{N_X}{D},
    \label{eq:X_appendix}
\end{equation}
with
\begin{equation}
    N_X=
    \pi_h\xi_h\bigl[p_0+p_1(1-\xi_c+\pi_c\xi_c)\bigr]
    +p_0\pi_c\xi_c(1-\pi_h\xi_h)
\end{equation}
and
\begin{equation}
    D=1-(1-\xi_h)
    \bigl[p_0-p_0\pi_c\xi_c+p_1(1-\xi_c+\pi_c\xi_c)\bigr].
\end{equation}

As shown in Sec.~\ref{sec3:B-1}, the probability that the outgoing
bit is in state $1$ is
\begin{equation}
\begin{split}
p_1'
&=p_0p_h^{\mathrm{ss}}(d)\pi_c\xi_c
  +p_1p_h^{\mathrm{ss}}(u)\bigl[1-(1-\pi_c)\xi_c\bigr]\\
&\quad+p_1p_h^{\mathrm{ss}}(d).
\end{split}
\end{equation}
Substituting $p_h^{\mathrm{ss}}(u)=\pi_h\xi_h+(1-\xi_h)X$
and $p_h^{\mathrm{ss}}(d)=1-p_h^{\mathrm{ss}}(u)$ gives
\begin{equation}
    p_1'=C_0+C_X X,
    \label{eq:P1prime_appendix}
\end{equation}
where
\begin{equation}
\begin{split}
    C_0
    &=p_0\pi_c\xi_c(1-\pi_h\xi_h)
      +p_1\pi_h\xi_h(1-\xi_c+\pi_c\xi_c)\\
    &\quad+p_1(1-\pi_h\xi_h)
\end{split}
\end{equation}
and
\begin{equation}
    C_X=-(1-\xi_h)\xi_c
    \bigl[p_0\pi_c+p_1(1-\pi_c)\bigr].
\end{equation}
Using Eq.~\eqref{eq:X_appendix} in Eq.~\eqref{eq:P1prime_appendix},
we obtain
\begin{equation}
    \Phi=p_1'-p_1
    =\frac{(C_0-p_1)D+C_XN_X}{D}.
    \label{eq:Phi_intermediate}
\end{equation}

To factorize the numerator, define
\begin{equation}
    K=2\pi_h\pi_c-\pi_h-\pi_c
\end{equation}
and
\begin{equation}
    \epsilon=\frac{\pi_c-\pi_h}{K}.
    \label{eq:epsilon_general}
\end{equation}
Substituting $C_0$, $C_X$, $N_X$, and $D$ into the numerator of
Eq.~\eqref{eq:Phi_intermediate} and collecting terms gives
\begin{align*}
(C_0-p_1)D+C_XN_X
&=\xi_c\xi_h
  \bigl[p_0\pi_c(1-\pi_h)-p_1\pi_h(1-\pi_c)\bigr]\\
&=\frac{\xi_c\xi_h}{2}
  \bigl[(1+\delta)\pi_c(1-\pi_h)
       -(1-\delta)\pi_h(1-\pi_c)\bigr]\\
&=\frac{\xi_c\xi_h}{2}
  \bigl[(\pi_c-\pi_h)
       +\delta(\pi_c+\pi_h-2\pi_h\pi_c)\bigr].
\end{align*}
Since $\pi_c-\pi_h=K\epsilon$ and
$\pi_c+\pi_h-2\pi_h\pi_c=-K$, it follows that
\begin{equation}
    (C_0-p_1)D+C_XN_X
    =-\frac{1}{2}(\delta-\epsilon)\xi_c\xi_h K.
\end{equation}
Hence,
\begin{equation}
    \Phi=-\frac{(\delta-\epsilon)\xi_c\xi_h K}{2D}.
\end{equation}

Using $p_0+p_1=1$, the denominator can be written as
\begin{align*}
D
&=\xi_h+(1-\xi_h)\xi_c
  \bigl[p_0\pi_c+p_1(1-\pi_c)\bigr]\\
&=\xi_h+\frac{(1-\xi_h)\xi_c}{2}
  \bigl[1+\delta(2\pi_c-1)\bigr].
\end{align*}
The current therefore becomes
\begin{equation}
    \Phi=(\delta-\epsilon)
    \frac{\xi_c\xi_h(\pi_h+\pi_c-2\pi_h\pi_c)}
         {2\xi_h+(1-\xi_h)\xi_c
          \bigl[1+\delta(2\pi_c-1)\bigr]}.
\end{equation}

In terms of the thermal parameters introduced in Sec.~\ref{sec3:B-2},
\begin{equation}
    \pi_h=\frac{1-\sigma}{2}, \qquad
    \pi_c=\frac{1-\omega}{2},
\end{equation}
where
\begin{equation}
    \sigma=\tanh\!\left(\frac{\beta_h\Delta E}{2}\right),
    \qquad
    \omega=\tanh\!\left(\frac{\beta_c\Delta E}{2}\right).
\end{equation}
Substituting these expressions into Eq.~\eqref{eq:epsilon_general}
yields
\begin{equation}
    \epsilon=\frac{\omega-\sigma}{1-\omega\sigma}.
\end{equation}
Using $\pi_h+\pi_c-2\pi_h\pi_c=(1-\sigma\omega)/2$
and $2\pi_c-1=-\omega$, we obtain
\begin{equation}
    \Phi=\frac{\delta-\epsilon}{2}
    \frac{\xi_c\xi_h(1-\sigma\omega)}
         {2\xi_h+(1-\xi_h)\xi_c(1-\delta\omega)}.
    \label{eq:Phi_parametrized}
\end{equation}

In the equilibrium-contact limit,
\begin{equation}
    \xi_h\to1, \qquad \xi_c\to1,
\end{equation}
Eq.~\eqref{eq:Phi_parametrized} reduces to
\begin{equation}
    \Phi=(\delta-\epsilon)\frac{1-\sigma\omega}{4},
\end{equation}
recovering the result of the equilibrium model.

\section{Exact optimization of the thermal-contact durations}
\label{app:exact_allocation}

For compactness, define
$a=1-\delta\omega$ and $K=1-\sigma\omega$.
For finite positive reservoir temperatures and
$-1\leq\delta\leq1$, these parameters satisfy
$0<a<2$ and $K>0$.
Differentiating Eq.~(\ref{eq:G_fixed_time}) gives
\begin{equation}
\frac{\partial G}{\partial x}
=
-\frac{K F(x)}
       {[2(x-\chi)+\chi a(1-x)]^2},
\end{equation}
where
\begin{equation}
F(x)
=
(2-\chi a)x^2
-2\chi(2-a)x
+\chi(2\chi-a).
\end{equation}
At the endpoints,
\begin{equation}
F(\chi)=-\chi a(1-\chi)^2<0,
\qquad
F(1)=2(1-\chi)^2>0.
\end{equation}
Since $F$ is an upward-opening quadratic,
exactly one of its roots lies in $(\chi,1)$.
This root is
\begin{equation}
x^*
=
\frac{\chi(2-a)+(1-\chi)\sqrt{2\chi a}}
     {2-\chi a}
=
\frac{2\chi+\sqrt{2\chi a}}
     {2+\sqrt{2\chi a}}.
\end{equation}
The derivative of $G$ changes from positive to
negative at this root, establishing the unique
global maximum. Substitution gives
\begin{equation}
G^*
=
\frac{2K(1-\chi)}
     {(2+\sqrt{2\chi a})^2}.
\end{equation}

To establish the cycle-time dependence before
optimization, rewrite Eq.~(\ref{Eq:G}) as
\begin{equation}
\frac{K}{G}=\frac{2}{1-e^{-r\mathcal T}}
+\frac{a}{e^{(1-r)\mathcal T}-1}.
\label{eq:reciprocal_G}
\end{equation}
At fixed $r\in(0,1)$ and $\delta$, this gives
\begin{equation}
\frac{K\mathcal T}{G}=
\left(1-\frac{a}{2}\right)\mathcal T
+\mathcal T\coth\left(\frac{r\mathcal T}{2}\right)
+\frac{a\mathcal T}{2}\coth\left(\frac{(1-r)\mathcal T}{2}\right).
\end{equation}
Each term on the right increases strictly with
$\mathcal T>0$, since $0<a<2$ and, for $z>0$,
\begin{equation}
\frac{d}{dz}(z\coth z)
=\frac{\sinh(2z)-2z}{2\sinh^2 z}>0.
\end{equation}
Since $K>0$ is independent of the cycle duration,
the strict increase of $K\mathcal T/G$ implies
that its reciprocal, and hence $G/\mathcal T$,
decreases strictly with $\mathcal T$.
In the refrigerator regime, $\delta>\epsilon$,
the cooling power
$\Theta_C=(\delta-\epsilon)G/(2\mathcal T)$
is a positive constant times $G/\mathcal T$
at fixed incoming-bit bias and reservoir
temperatures. Therefore, the cooling power
decreases strictly with the cycle duration
for every fixed allocation and bias.
To establish the corresponding result after optimization,
let $r_2$ maximize the cooling power at $\mathcal T_2$
for a fixed refrigerator bias, with $\mathcal T_2>\mathcal T_1>0$.
Then
\begin{equation}
\Theta_C(r_2,\mathcal T_2)<\Theta_C(r_2,\mathcal T_1)
\leq\Theta_C(r^*(\mathcal T_1),\mathcal T_1).
\end{equation}
In particular, the result holds at the maximum-CPC bias
$\delta=1$. Since the optimum is interior and the exact
allocation is smooth, the derivative of the optimized
power equals its partial derivative with respect to
$\mathcal T$ at the optimum and is strictly negative.

\section{Efficiency at maximum erasure power in the
high-temperature limit}
\label{app:high_temperature_emp}

In this appendix, we derive the high-temperature
limit of the efficiency at maximum erasure power.
We use $\Delta E=1$ and $\tau_h=\tau_c=1$, as in
the main text, and take $T_h,T_c\to\infty$ at a
fixed temperature ratio $T_h/T_c>1$ and a fixed
cycle duration $\mathcal T>0$.

\subsection{High-temperature expansion of the optimal current}
The scaling of the incoming-bit bias follows
from the condition for information erasure.
Writing the outgoing-bit bias as
$\delta'=(1-G)\delta+G\epsilon$,
the condition $\Delta S_{\mathrm{bit}}<0$ is equivalent
to $|\delta'|>|\delta|$.
Together with $\delta<\epsilon$, this yields
\begin{equation}
-\frac{G}{2-G}\epsilon<\delta<\epsilon.
\label{eq:erasure_bias_bound}
\end{equation}
Since $G$ is bounded, the admissible incoming-bit
biases scale as $\delta=O(\epsilon)$.
Both the incoming and outgoing bit probabilities
therefore approach $1/2$ in the
high-temperature limit.

The thermal parameters satisfy
\begin{equation}
\sigma=\tanh\left(\frac{\beta_h}{2}\right)
\simeq\frac{\beta_h}{2},
\qquad
\omega=\tanh\left(\frac{\beta_c}{2}\right)
\simeq\frac{\beta_c}{2}.
\end{equation}
Consequently,
\begin{equation}
\epsilon
=
\frac{\omega-\sigma}{1-\sigma\omega}
\simeq
\frac{\beta_c-\beta_h}{2}.
\label{eq:app_emp_epsilon}
\end{equation}

For a fixed incoming-bit bias $\delta$, the current
at the allocation maximizing $G$ is
\begin{equation}
\Phi^*
=
\frac{(\delta-\epsilon)(1-\sigma\omega)(1-\chi)}
     {\left[2+\sqrt{2\chi(1-\delta\omega)}\right]^2},
\qquad
\chi=e^{-\mathcal T}.
\label{eq:app_emp_exact_current}
\end{equation}
For biases that permit erasure, this allocation
also maximizes the erasure power at fixed $\delta$.

In the high-temperature limit, the erasure regime
is confined to biases near $\delta=0$.
Keeping the leading terms in
Eq.~(\ref{eq:app_emp_exact_current}), we obtain
\begin{equation}
\Phi^*\simeq A(\delta-\epsilon),
\qquad
A\equiv
\frac{1-\chi}{(2+\sqrt{2\chi})^2}.
\label{eq:app_emp_current}
\end{equation}
The factor $A$ depends only on the cycle duration
and satisfies $0<A<1/4$ for finite
$\mathcal T>0$.

\subsection{Optimal incoming-bit bias}

The incoming and outgoing probabilities of state
$1$ are
\begin{equation}
p_1=\frac{1-\delta}{2},
\qquad
p'_1=p_1+\Phi^*.
\end{equation}
Using the scaling established above, we expand
the binary entropy about equal probabilities,
\begin{equation}
h\left(\frac12+x\right)
=
\ln2-2x^2+O(x^4),
\end{equation}
gives
\begin{equation}
\begin{split}
\Delta S_{\mathrm{bit}}
&=h(p'_1)-h(p_1)
\\
&\simeq
-2\left[-\frac{\delta}{2}
        +A(\delta-\epsilon)\right]^2
+2\left(\frac{\delta}{2}\right)^2
\\
&=
2A(\delta-\epsilon)
\left[(1-A)\delta+A\epsilon\right].
\end{split}
\label{eq:app_emp_entropy}
\end{equation}

Since $A>0$ and $\epsilon>0$, the conditions
$\Phi^*<0$ and $\Delta S_{\mathrm{bit}}<0$ yield, to leading
order,
\begin{equation}
-\frac{A}{1-A}\epsilon
<
\delta
<
\epsilon.
\label{eq:app_emp_erasure_interval}
\end{equation}
At the optimal time allocation, the erasure power
is therefore
\begin{equation}
\Theta_E^{\mathrm{opt}}(\delta;\mathcal T)
\simeq
-\frac{2AT_h}{\mathcal T}
(\delta-\epsilon)
\left[(1-A)\delta+A\epsilon\right].
\label{eq:app_emp_power}
\end{equation}
Differentiating with respect to $\delta$ gives
\begin{equation}
\frac{\partial\Theta_E^{\mathrm{opt}}}{\partial\delta}
\simeq
-\frac{2AT_h}{\mathcal T}
\left[2(1-A)\delta-(1-2A)\epsilon\right].
\end{equation}
The maximum occurs at
\begin{equation}
\delta_{\mathrm{opt}}
\simeq
\frac{1-2A}{2(1-A)}\epsilon.
\label{eq:app_emp_optimal_bias}
\end{equation}
This bias lies within the erasure interval in
Eq.~(\ref{eq:app_emp_erasure_interval}).
Moreover,
\begin{equation}
\frac{\partial^2\Theta_E^{\mathrm{opt}}}
     {\partial\delta^2}
\simeq
-\frac{4A(1-A)T_h}{\mathcal T}<0,
\end{equation}
confirming that the stationary point is a maximum
within the leading-order description.

Substituting Eq.~(\ref{eq:app_emp_optimal_bias})
into Eqs.~(\ref{eq:app_emp_current}) and
(\ref{eq:app_emp_entropy}), we obtain
\begin{equation}
\Phi_{\mathrm{opt}}
\simeq
-\frac{A}{2(1-A)}\epsilon,
\label{eq:app_emp_optimal_current}
\end{equation}
and
\begin{equation}
\Delta S_{\mathrm{bit},\mathrm{opt}}
\simeq
-\frac{A}{2(1-A)}\epsilon^2.
\label{eq:app_emp_optimal_entropy}
\end{equation}
Here the subscript ``opt'' denotes optimization
over both the time allocation and the incoming-bit
bias. The resulting maximum erasure power is
\begin{equation}
\Theta_E^{\max}
\simeq
\frac{AT_h}{2(1-A)\mathcal T}\epsilon^2.
\label{eq:app_emp_maximum_power}
\end{equation}

\subsection{Limiting efficiency}

Using Eq.~(\ref{eta}), the efficiency at maximum
erasure power can be written as
\begin{equation}
\eta^*
=
\frac{1}
{1+\Phi_{\mathrm{opt}}/
       (T_h\Delta S_{\mathrm{bit},\mathrm{opt}})}.
\end{equation}
Equations~(\ref{eq:app_emp_optimal_current}) and
(\ref{eq:app_emp_optimal_entropy}) give
\begin{equation}
\frac{\Phi_{\mathrm{opt}}}
     {T_h\Delta S_{\mathrm{bit},\mathrm{opt}}}
\simeq
\frac{1}{T_h\epsilon}
=
\frac{\beta_h}{\epsilon}.
\end{equation}
The common factor $A/[2(1-A)]$ cancels, eliminating
the cycle-time dependence at leading order.
Using Eq.~(\ref{eq:app_emp_epsilon}), we therefore
find
\begin{equation}
\begin{split}
\eta^*
&\simeq
\frac{\epsilon}{\epsilon+\beta_h}
\\
&\simeq
\frac{\beta_c-\beta_h}{\beta_c+\beta_h}
=
\frac{1-T_c/T_h}{1+T_c/T_h}.
\end{split}
\end{equation}
Hence,
\begin{equation}
\boxed{
\lim_{\substack{T_h,T_c\to\infty\\ T_h/T_c\ \mathrm{fixed}}}
\eta^*
=
\frac{\eta_C}{2-\eta_C},
}
\label{eq:app_emp_limit}
\end{equation}
where $\eta_C=1-T_c/T_h$.

This limiting efficiency is independent of the
fixed cycle duration. The optimal bias
and maximum erasure power nevertheless retain
their dependence on $\mathcal T$ through $A$.
At fixed temperature ratio and cycle duration,
Eq.~(\ref{eq:app_emp_maximum_power}) also shows
that the maximum erasure power tends to zero
as the reservoir temperatures increase.
The finite limiting efficiency is therefore
the ratio of vanishing work output and heat input.
Its value coincides with the upper EMP bound
of low-dissipation heat engines
\cite{PhysRevLett.105.150603}.

\twocolumngrid
\bibliographystyle{apsrev4-2}
\bibliography{References}%apssamp Produces the bibliography via BibTeX.

@article{Smoluchowski1912,
author = {Smoluchowski, Marian},
journal = {Pisma Mariana Smoluchowskiego},
language = {ger},
number = {1},
pages = {226-251},
title = {Experimentell nachweisbare, der üblichen Thermodynamik widersprechende Molekularphänomene},
url = {http://eudml.org/doc/215787},
volume = {2},
year = {1927},
}

@article{OPenrose1979,
doi = {10.1088/0034-4885/42/12/002},
url = {https://dx.doi.org/10.1088/0034-4885/42/12/002},
year = {1979},
month = {dec},
publisher = {},
volume = {42},
number = {12},
pages = {1937},
author = {Oliver Penrose},
title = {Foundations of statistical mechanics},
journal = {Reports on Progress in Physics}
}

@Article{Bennett1982,
author={Bennett, Charles H.},
title={The thermodynamics of computation---a review},
journal={International Journal of Theoretical Physics},
year={1982},
month={Dec},
day={01},
volume={21},
number={12},
pages={905-940},
issn={1572-9575},
doi={10.1007/BF02084158},
url={https://doi.org/10.1007/BF02084158}
}

@article{Bennett1985,
 ISSN = {00368733, 19467087},
 URL = {http://www.jstor.org/stable/24967723},
 author = {Charles H. Bennett and Rolf Landauer},
 journal = {Scientific American},
 number = {1},
 pages = {48--57},
 publisher = {Scientific American, a division of Nature America, Inc.},
 title = {The Fundamental Physical Limits of Computation},
 urldate = {2024-11-14},
 volume = {253},
 year = {1985}
}

@article{Maruyama2009,
  title = {Colloquium: The physics of Maxwell's demon and information},
  author = {Maruyama, Koji and Nori, Franco and Vedral, Vlatko},
  journal = {Reviews of Modern Physics},
  volume = {81},
  issue = {1},
  pages = {1--23},
  numpages = {0},
  year = {2009},
  month = {Jan},
  publisher = {American Physical Society},
  doi = {10.1103/RevModPhys.81.1},
  url = {https://link.aps.org/doi/10.1103/RevModPhys.81.1}
}

@article{Mandal2013a,
author = {Mandal, Dibyendu and Quan, Haitao and Jarzynski, Christopher},
doi = {10.1103/PhysRevLett.111.030602},
issn = {0031-9007},
journal = {Physical Review Letters},
number = {3},
pages = {030602},
title = {{Maxwell's Refrigerator: An Exactly Solvable Model Supplemental Material}},
url = {http://link.aps.org/doi/10.1103/PhysRevLett.111.030602},
volume = {111},
year = {2013}
}

@Article{Parrondo2015,
author={Parrondo, Juan M. R.
and Horowitz, Jordan M.
and Sagawa, Takahiro},
title={Thermodynamics of information},
journal={Nature Physics},
year={2015},
month={Feb},
day={01},
volume={11},
number={2},
pages={131-139},
issn={1745-2481},
doi={10.1038/nphys3230},
url={https://doi.org/10.1038/nphys3230}
}

@article{sagawa2010generalized,
  title = {Generalized Jarzynski Equality under Nonequilibrium Feedback Control},
  author = {Sagawa, T. and Ueda, M.},
  journal = {Physical Review Letters},
  volume = {104},
  issue = {9},
  pages = {090602},
  numpages = {4},
  year = {2010},
  month = {Mar},
  publisher = {American Physical Society},
  doi = {10.1103/PhysRevLett.104.090602},
  url = {https://link.aps.org/doi/10.1103/PhysRevLett.104.090602}
}

@Article{Berut2012,
author={B{\'e}rut, Antoine
and Arakelyan, Artak
and Petrosyan, Artyom
and Ciliberto, Sergio
and Dillenschneider, Raoul
and Lutz, Eric},
title={Experimental verification of Landauer's principle linking information and thermodynamics},
journal={Nature},
year={2012},
month={Mar},
day={01},
volume={483},
number={7388},
pages={187-189},
issn={1476-4687},
doi={10.1038/nature10872},
url={https://doi.org/10.1038/nature10872}
}

@InCollection{Maroney:2009,
	author       =	{Maroney, Owen},
	title        =	{{Information Processing and Thermodynamic Entropy}},
	booktitle    =	{The {Stanford} Encyclopedia of Philosophy},
	editor       =	{Edward N. Zalta},
	url          =	{https://plato.stanford.edu/archives/fall2009/entries/information-entropy/},
	year         =	{2009},
	edition      =	{{F}all 2009},
	publisher    =	{Metaphysics Research Lab, Stanford University}
}

@Article{toyabe2010experimental,
author={Toyabe, Shoichi
and Sagawa, Takahiro
and Ueda, Masahito
and Muneyuki, Eiro
and Sano, Masaki},
title={Experimental demonstration of information-to-energy conversion and validation of the generalized Jarzynski equality},
journal={Nature Physics},
year={2010},
month={Dec},
day={01},
volume={6},
number={12},
pages={988-992},
issn={1745-2481},
doi={10.1038/nphys1821},
url={https://doi.org/10.1038/nphys1821}
}

@article{sagawa2009minimal,
  title = {Minimal Energy Cost for Thermodynamic Information Processing: Measurement and Information Erasure},
  author = {Sagawa, T. and Ueda, M.},
  journal = {Physical Review Letters},
  volume = {102},
  issue = {25},
  pages = {250602},
  numpages = {4},
  year = {2009},
  month = {Jun},
  publisher = {American Physical Society},
  doi = {10.1103/PhysRevLett.102.250602},
  url = {https://link.aps.org/doi/10.1103/PhysRevLett.102.250602}
}

@article{brillouin1951maxwell,
    author = {Brillouin, Léon},
    title = {Maxwell's Demon Cannot Operate: Information and Entropy. I},
    journal = {Journal of Applied Physics},
    volume = {22},
    number = {3},
    pages = {334-337},
    year = {1951},
    month = {03},
    issn = {0021-8979},
    doi = {10.1063/1.1699951},
    url = {https://doi.org/10.1063/1.1699951},
    eprint = {https://pubs.aip.org/aip/jap/article-pdf/22/3/334/18310095/334\_1\_online.pdf},
}

@book{gabor1961iv,
editors = {E. Wolf},
series = {Progress in Optics},
title = {IV Light and Information},
publisher = {Elsevier},
volume = {1},
pages = {109-153},
year = {1961},
issn = {0079-6638},
doi = {https://doi.org/10.1016/S0079-6638(08)70609-7},
url = {https://www.sciencedirect.com/science/article/pii/S0079663808706097},
author = {Dennis Gabor}
}

@article{rothstein1951information,
author = {Jerome Rothstein },
title = {Information, Measurement, and Quantum Mechanics},
journal = {Science},
volume = {114},
number = {2955},
pages = {171-175},
year = {1951},
doi = {10.1126/science.114.2955.171},
URL = {https://www.science.org/doi/abs/10.1126/science.114.2955.171}
}

@article{koski2014experimental,
  title = {Experimental Observation of the Role of Mutual Information in the Nonequilibrium Dynamics of a Maxwell Demon},
  author = {Koski, Jonne V. and Maisi, Ville F. and Sagawa, Takahiro and Pekola, Jukka P.},
  journal = {Physical Review Letters},
  volume = {113},
  issue = {3},
  pages = {030601},
  numpages = {5},
  year = {2014},
  month = {Jul},
  publisher = {American Physical Society},
  doi = {10.1103/PhysRevLett.113.030601},
  url = {https://link.aps.org/doi/10.1103/PhysRevLett.113.030601}
}

@article{camati2016experimental,
  title = {Experimental Rectification of Entropy Production by Maxwell's Demon in a Quantum System},
  author = {Camati, Patrice A. and Peterson, John P. S. and Batalh\~ao, Tiago B. and Micadei, Kaonan and Souza, Alexandre M. and Sarthour, Roberto S. and Oliveira, Ivan S. and Serra, Roberto M.},
  journal = {Physical Review Letters},
  volume = {117},
  issue = {24},
  pages = {240502},
  numpages = {6},
  year = {2016},
  month = {Dec},
  publisher = {American Physical Society},
  doi = {10.1103/PhysRevLett.117.240502},
  url = {https://link.aps.org/doi/10.1103/PhysRevLett.117.240502}
}

@article{naghiloo2018information,
  title = {Information Gain and Loss for a Quantum Maxwell's Demon},
  author = {Naghiloo, Mahdi and Alonso, J J. and Romito, Alessandro and Lutz, Eric and Murch, Kater},
  journal = {Physical Review Letters},
  volume = {121},
  issue = {3},
  pages = {030604},
  numpages = {6},
  year = {2018},
  month = {Jul},
  publisher = {American Physical Society},
  doi = {10.1103/PhysRevLett.121.030604},
  url = {https://link.aps.org/doi/10.1103/PhysRevLett.121.030604}
}

@Article{chida2017power,
author={Chida, Kensaku
and Desai, Samarth
and Nishiguchi, Katsuhiko
and Fujiwara, Akira},
title={Power generator driven by Maxwell's demon},
journal={Nature Communications},
year={2017},
month={May},
day={16},
volume={8},
number={1},
pages={15301},
issn={2041-1723},
doi={10.1038/ncomms15301},
url={https://doi.org/10.1038/ncomms15301}
}

@article {Mandal2012,
	author = {Mandal, Dibyendu and Jarzynski, Christopher},
	title = {Work and information processing in a solvable model of Maxwell{\textquoteright}s demon},
	volume = {109},
	number = {29},
	pages = {11641--11645},
	year = {2012},
	doi = {10.1073/pnas.1204263109},
	publisher = {National Academy of Sciences},
	issn = {0027-8424},
	URL = {https://www.pnas.org/content/109/29/11641},
	eprint = {https://www.pnas.org/content/109/29/11641.full.pdf},
	journal = {Proceedings of the National Academy of Sciences}
}

@Book{ClerkMaxwell:1871:TH,
  author =       "James {Clerk Maxwell}",
  title =        "Theory of Heat",
  publisher =    "Longmans, Green, and Co.",
  address =      "London, UK",
  year =         "1871",
  LCCN =         "????",
  bibdate =      "Thu Jul 06 07:56:38 2017",
  bibsource =    "http://www.math.utah.edu/pub/bibnet/authors/c/clerk-maxwell-james.bib",
  URL =          "https://hdl.handle.net/2027/nyp.33433057781498;
                 https://hdl.handle.net/2027/nyp.33433069099806",
  acknowledgement = ack-nhfb,
  author-dates = "James Clerk Maxwell (1831--1879)",
  remark =       "First of at least 11 editions (1871--1894).",
}

@article{Schmiedl_2007,
	doi = {10.1209/0295-5075/81/20003},
	url = {https://doi.org/10.1209%2F0295-5075%2F81%2F20003},
	year = 2007,
	month = {dec},
	publisher = {{IOP} Publishing},
	volume = {81},
	number = {2},
	pages = {20003},
	author = {T. Schmiedl and Udo Seifert},
	title = {Efficiency at maximum power: An analytically solvable model for stochastic heat engines},
	journal = {{EPL} (Europhysics Letters)}
}

@article{Horowitz2014,
  title = {Thermodynamics with Continuous Information Flow},
  author = {Horowitz, J. M. and Esposito, M.},
  journal = {Physical Review X},
  volume = {4},
  issue = {3},
  pages = {031015},
  numpages = {11},
  year = {2014},
  month = {Jul},
  publisher = {American Physical Society},
  doi = {10.1103/PhysRevX.4.031015},
  url = {https://link.aps.org/doi/10.1103/PhysRevX.4.031015}
}

@article{
saha2021maximizing,
author = {Tushar K. Saha  and Joseph N. E. Lucero  and Jannik Ehrich  and David A. Sivak  and John Bechhoefer },
title = {Maximizing power and velocity of an information engine},
journal = {Proceedings of the National Academy of Sciences},
volume = {118},
number = {20},
pages = {e2023356118},
year = {2021},
doi = {10.1073/pnas.2023356118},
URL = {https://www.pnas.org/doi/abs/10.1073/pnas.2023356118},
eprint = {https://www.pnas.org/doi/pdf/10.1073/pnas.2023356118}}

@article{averin2011maxwell,
  title = {Maxwell's demon based on a single-electron pump},
  author = {Averin, Dmitri V. and M\"ott\"onen, Mikko and Pekola, Jukka P.},
  journal = {Physical Review B},
  volume = {84},
  issue = {24},
  pages = {245448},
  numpages = {5},
  year = {2011},
  month = {Dec},
  publisher = {American Physical Society},
  doi = {10.1103/PhysRevB.84.245448},
  url = {https://link.aps.org/doi/10.1103/PhysRevB.84.245448}
}

@article{ashida2014general,
  title = {General achievable bound of extractable work under feedback control},
  author = {Ashida, Yuto and Funo, Ken and Murashita, Y\^uto and Ueda, Masahito},
  journal = {Physical Review E},
  volume = {90},
  issue = {5},
  pages = {052125},
  numpages = {8},
  year = {2014},
  month = {Nov},
  publisher = {American Physical Society},
  doi = {10.1103/PhysRevE.90.052125},
  url = {https://link.aps.org/doi/10.1103/PhysRevE.90.052125}
}

@book{cover1999elements,
  title={Elements of Information Theory},
  author={Cover, Thomas .M.},
  isbn={9788126508143},
  lccn={90045484},
  series={Wiley series in telecommunications and signal processing},
  url={https://books.google.co.in/books?id=3yGJrqyanyYC},
  year={1999},
  publisher={Wiley-India}
}

@article{paneru2018lossless,
  title = {Lossless Brownian Information Engine},
  author = {Paneru, Govind and Lee, Dong Yun and Tlusty, Tsvi and Pak, Hyuk Kyu},
  journal = {Physical Review Letters},
  volume = {120},
  issue = {2},
  pages = {020601},
  numpages = {5},
  year = {2018},
  month = {Jan},
  publisher = {American Physical Society},
  doi = {10.1103/PhysRevLett.120.020601},
  url = {https://link.aps.org/doi/10.1103/PhysRevLett.120.020601}
}

@article{paneru2018optimal,
  title = {Optimal tuning of a Brownian information engine operating in a nonequilibrium steady state},
  author = {Paneru, Govind and Lee, Dong Yun and Park, Jong-Min and Park, Jin Tae and Noh, Jae Dong and Pak, Hyuk Kyu},
  journal = {Physical Review E},
  volume = {98},
  issue = {5},
  pages = {052119},
  numpages = {7},
  year = {2018},
  month = {Nov},
  publisher = {American Physical Society},
  doi = {10.1103/PhysRevE.98.052119},
  url = {https://link.aps.org/doi/10.1103/PhysRevE.98.052119}
}

@article{PhysRevResearch.2.032025,
  title = {Autonomous Maxwell's demon in a cavity QED system},
  author = {Najera-Santos, Baldo-Luis and Camati, Patrice A. and M\'etillon, Valentin and Brune, Michel and Raimond, Jean-Michel and Auff\`eves, Alexia and Dotsenko, Igor},
  journal = {Physical Review Research},
  volume = {2},
  issue = {3},
  pages = {032025(R)},
  numpages = {5},
  year = {2020},
  month = {Jul},
  publisher = {American Physical Society},
  doi = {10.1103/PhysRevResearch.2.032025},
  url = {https://link.aps.org/doi/10.1103/PhysRevResearch.2.032025}
}

@Article{Szilard1929,
author={Szilard, Leo},
title={{\"u}ber die Entropieverminderung in einem thermodynamischen System bei Eingriffen intelligenter Wesen},
journal={Zeitschrift f{\"u}r Physik},
year={1929},
month={Nov},
day={01},
volume={53},
number={11},
pages={840-856},
issn={0044-3328},
doi={10.1007/BF01341281},
url={https://doi.org/10.1007/BF01341281}
}

@article{Feynman:1963:FLP,
    author = {Feynman, Richard P. and Leighton, Robert B. and Sands, Matthew and Hafner, E. M.},
    title = {The {Feynman} Lectures on Physics; Vol. I},
    journal = {American Journal of Physics},
    volume = {33},
    number = {9},
    pages = {750-752},
    year = {1965},
    month = {09},
    issn = {0002-9505},
    doi = {10.1119/1.1972241},
    url = {https://doi.org/10.1119/1.1972241},
    eprint = {https://pubs.aip.org/aapt/ajp/article-pdf/33/9/750/11994259/750\_1\_online.pdf},
}

@article{Matthew2024,
  title = {Information Arbitrage in Bipartite Heat Engines},
  author = {Leighton, Matthew P. and Ehrich, Jannik and Sivak, David A.},
  journal = {Physical Review X},
  volume = {14},
  issue = {4},
  pages = {041038},
  numpages = {25},
  year = {2024},
  month = {Nov},
  publisher = {American Physical Society},
  doi = {10.1103/PhysRevX.14.041038},
  url = {https://link.aps.org/doi/10.1103/PhysRevX.14.041038}
}

@article{sagawa2012,
  title = {Fluctuation Theorem with Information Exchange: Role of Correlations in Stochastic Thermodynamics},
  author = {Sagawa, Takahiro and Ueda, Masahito},
  journal = {Physical Review Letters},
  volume = {109},
  issue = {18},
  pages = {180602},
  numpages = {5},
  year = {2012},
  month = {Nov},
  publisher = {American Physical Society},
  doi = {10.1103/PhysRevLett.109.180602},
  url = {https://link.aps.org/doi/10.1103/PhysRevLett.109.180602}
}

@article{annurev_2025_molecu,
   author = "Leighton, M. P. and Sivak, D. A.",
   title = "Flow of Energy and Information in Molecular Machines", 
   journal= "Annual Review of Physical Chemistry",
   year = "2025",
   volume = "76",
   number = "Volume 76, 2025",
   pages = "379-403",
   doi = "https://doi.org/10.1146/annurev-physchem-082423-030023",
   url = "https://www.annualreviews.org/content/journals/10.1146/annurev-physchem-082423-030023",
   publisher = "Annual Reviews",
   issn = "1545-1593",
   type = "Journal Article",
  }

@ARTICLE{sivak23,
    
AUTHOR={Ehrich, Jannik  and Sivak, David A. },
           
TITLE={Energy and information flows in autonomous systems},
          
JOURNAL={Frontiers in Physics},
          
VOLUME={Volume 11 - 2023},
  
YEAR={2023},
  
URL={https://www.frontiersin.org/journals/physics/articles/10.3389/fphy.2023.1108357},
  
DOI={10.3389/fphy.2023.1108357},
  
ISSN={2296-424X}}

@Article{Amano2022,
author={Amano, S.
and Esposito, M.
and Kreidt, E.
and Leigh, D. A.
and Penocchio, E.
and Roberts, B. M. W.},
title={Insights from an information thermodynamics analysis of a synthetic molecular motor},
journal={Nature Chemistry},
year={2022},
month={May},
day={01},
volume={14},
number={5},
pages={530-537},
issn={1755-4349},
doi={10.1038/s41557-022-00899-z},
url={https://doi.org/10.1038/s41557-022-00899-z}
}

@article{PhysRevResearch.5.043280,
  title = {Universal bounds on the performance of information-thermodynamic engine},
  author = {Tanogami, T. and Van Vu, T. and Saito, K.},
  journal = {Physical Review Research},
  volume = {5},
  issue = {4},
  pages = {043280},
  numpages = {24},
  year = {2023},
  month = {Dec},
  publisher = {American Physical Society},
  doi = {10.1103/PhysRevResearch.5.043280},
  url = {https://link.aps.org/doi/10.1103/PhysRevResearch.5.043280}
}

@article{PhysRevE.103.022131,
  title = {Efficiency estimation for an equilibrium version of the Maxwell refrigerator},
  author = {Joseph, Toby and V., Kiran},
  journal = {Physical Review E},
  volume = {103},
  issue = {2},
  pages = {022131},
  numpages = {8},
  year = {2021},
  month = {Feb},
  publisher = {American Physical Society},
  doi = {10.1103/PhysRevE.103.022131},
  url = {https://link.aps.org/doi/10.1103/PhysRevE.103.022131}
}

@article{PhysRevResearch.5.043066,
  title = {Designing autonomous Maxwell's demon via stochastic resetting},
  author = {Bao, Ruicheng and Cao, Zhiyu and Zheng, Jiming and Hou, Zhonghuai},
  journal = {Physical Review Research},
  volume = {5},
  issue = {4},
  pages = {043066},
  numpages = {17},
  year = {2023},
  month = {Oct},
  publisher = {American Physical Society},
  doi = {10.1103/PhysRevResearch.5.043066},
  url = {https://link.aps.org/doi/10.1103/PhysRevResearch.5.043066}
}

@article{PhysRevLett.105.150603,
  title = {Efficiency at Maximum Power of Low-Dissipation Carnot Engines},
  author = {Esposito, Massimiliano and Kawai, Ryoichi and Lindenberg, Katja and Van den Broeck, Christian},
  journal = {Physical Review Letters},
  volume = {105},
  issue = {15},
  pages = {150603},
  numpages = {4},
  year = {2010},
  month = {Oct},
  publisher = {American Physical Society},
  doi = {10.1103/PhysRevLett.105.150603},
  url = {https://link.aps.org/doi/10.1103/PhysRevLett.105.150603}
}

@article{n121-br2w,
  title = {Information thermodynamics of cellular ion pumps},
  author = {Jim\'enez-Paz, Juli\'an D. and Leighton, Matthew P. and Sivak, David A.},
  journal = {Physical Review Research},
  volume = {8},
  issue = {1},
  pages = {013155},
  numpages = {9},
  year = {2026},
  month = {Feb},
  publisher = {American Physical Society},
  doi = {10.1103/n121-br2w},
  url = {https://link.aps.org/doi/10.1103/n121-br2w}
}

@article{PhysRevE.110.034102,
  title = {Efficiency bounds for bipartite information-thermodynamic systems},
  author = {Xia, Shihao and Han, Shuanglong and Pan, Ousi and Pan, Yuzhuo and Chen, Jincan and Su, Shanhe},
  journal = {Physical Review E},
  volume = {110},
  issue = {3},
  pages = {034102},
  numpages = {7},
  year = {2024},
  month = {Sep},
  publisher = {American Physical Society},
  doi = {10.1103/PhysRevE.110.034102},
  url = {https://link.aps.org/doi/10.1103/PhysRevE.110.034102}
}

@Article{Blickle2012,
author={Blickle, Valentin
and Bechinger, Clemens},
title={Realization of a micrometre-sized stochastic heat engine},
journal={Nature Physics},
year={2012},
month={Feb},
day={01},
volume={8},
number={2},
pages={143-146},
issn={1745-2481},
doi={10.1038/nphys2163},
url={https://doi.org/10.1038/nphys2163}
}

@article{PhysRevE.93.032146,
  title = {Optimal tuning of a confined Brownian information engine},
  author = {Park, Jong-Min and Lee, Jae Sung and Noh, Jae Dong},
  journal = {Physical Review E},
  volume = {93},
  issue = {3},
  pages = {032146},
  numpages = {8},
  year = {2016},
  month = {Mar},
  publisher = {American Physical Society},
  doi = {10.1103/PhysRevE.93.032146},
  url = {https://link.aps.org/doi/10.1103/PhysRevE.93.032146}
}

@misc{Chen2026,
  author        = {Chen, Wanyan and Chen, Miao and Ma, Yu-Han},
  title         = {Finite-Time Thermodynamics of an
                   Autonomous Information Machine},
  year          = {2026},
  eprint        = {2604.15953},
  archivePrefix = {arXiv}
}

\end{document}